\documentclass[aps,prb,twocolumn,superscriptaddress,10pt]{revtex4-2}
\usepackage{bm}                     
\usepackage{graphicx}               
\usepackage{graphics}               
\usepackage{amsmath}                
\usepackage{amsfonts}               
\usepackage{amssymb}                
\usepackage{makeidx}                
\usepackage{wasysym}                
\usepackage{bbold}                  
\usepackage[makeroom]{cancel}       
\usepackage[utf8]{inputenc}         
\usepackage[normalem]{ulem}         
\usepackage{xcolor}                 
\usepackage{soul}                   
\usepackage{float}                  
\usepackage{physics}                
\usepackage{IEEEtrantools}          
\usepackage{mathrsfs}
\usepackage[T1]{fontenc}
\usepackage[utf8]{inputenc}

\newcommand{\be}{\begin{equation}}
\newcommand{\ee}{\end{equation}}
\newcommand{\ba}   {\begin{eqnarray}}
\newcommand{\ea}   {\end{eqnarray}}

\usepackage[unicode=true,pdfusetitle,
 bookmarks=true,bookmarksnumbered=false,bookmarksopen=false,
 breaklinks=false,pdfborder={0 0 1},backref=false,colorlinks=false]
 {hyperref}
\hypersetup{
 colorlinks,linkcolor=blue,citecolor=blue,urlcolor=blue}

\definecolor{navy}{RGB}{0,0,128}
\definecolor{royalblue}{RGB}{65,105,225}
\definecolor{darkorange}{RGB}{204,85,0} 
\definecolor{forestgreen}{RGB}{34,139,34}

\begin{document}

\preprint{APS/123-QED}
\title{Orbital Rashba-Edelstein effect in helical chains: Geometry and orbital hybridization}

\author{Raymond J. Valencia}
\email{raymond.valencia@inl.int}
\affiliation{International Iberian Nanotechnology Laboratory (INL), Av. Mestre José Veiga, 4715-330 Braga, Portugal}
\author{Kevin J. U. Vidarte}
\email{kevin.urcia@inl.int}
\affiliation{International Iberian Nanotechnology Laboratory (INL), Av. Mestre José Veiga, 4715-330 Braga, Portugal}

\author{Tatiana G. Rappoport}
\email{tatiana.rappoport@inl.int}
\affiliation{International Iberian Nanotechnology Laboratory (INL), Av. Mestre José Veiga, 4715-330 Braga, Portugal}
\affiliation{Centro Brasileiro de Pesquisas Físicas (CBPF), Rua Dr Xavier Sigaud 150, Urca, 22290-180, Rio de Janeiro-RJ, Brazil}

\date{\today}
\begin{abstract}
Chiral geometry can produce a current-induced orbital polarization even
in the absence of spin-orbit coupling. We investigate how geometry and
orbital hybridization control this response through the orbital
Rashba-Edelstein effect in helical chains. Using an $sp^3$ tight-binding
model and semiclassical transport theory, we calculate the induced atomic
orbital angular momentum and its relation to the electrical current.
The orbital polarization reverses with the handedness of the helix,
whereas the conductivity remains unchanged. We find that the response
depends nonmonotonically on the helical geometry and can be enhanced by
orbital hybridization. Its sensitivity to temperature is governed by the
electronic bandwidth, with a finite response persisting at room
temperature for the parameters considered. A minimal analytical model
identifies the orbital couplings required for the effect and shows how
symmetry can cancel the response despite finite inter-orbital mixing.
These results help to clarify how the electronic structure of helical conductors
determines their current-induced orbital polarization.
\end{abstract}


\maketitle

\section{Introduction}
\label{Sec:introduction}

The chirality-induced spin selectivity (CISS) effect, whereby electrons traversing a helical molecule become spin-polarized according to the handedness of the molecule, was first observed experimentally in 1999~\cite{ray1999asymmetric}. Subsequent experiments on a variety of chiral organic molecules, including DNA and chiral oligopeptides~\cite{gohler2011spin,kettner2015spin,ravi2013magnetoresistance}, have consistently reported a spin polarization induced by the chiral geometry of the molecule. This effect has been explored for the development of new technologies, such as the separation of enantiomers~\cite{BanerjeeGhosh2018,Tassinari2019}, magnetic memories that operate without electrical currents or magnetic fields~\cite{BenDor2017,Dor2013}, room-temperature spin light-emitting diodes~\cite{Kim2021,Hautzinger2024}, and spin-controlled electrocatalysis~\cite{Mtangi2017,Liang2022}. 

However, the physical mechanism underlying the CISS effect remains unresolved. Several theoretical studies have explored minimal models to capture its origin, attributing the effect to spin-orbit coupling (SOC)~\cite{yeganeh2009chiral,gutierrez2012spin,guo2014spin,varela2014inelastic,varela2016effective}. 
Nevertheless, the chiral organic molecules used in the experiments exhibit only weak SOC, and the resulting theoretical predictions differ from the experimental observations by several orders of magnitude~\cite{sala2026spin,upadhyay2026weak}. 
Other theoretical proposals suggest that an additional contribution must be responsible for the large spin selectivity, and that this contribution may arise from the orbital angular momentum (OAM) of the molecules~\cite{ghosh2026chirality,Adhikari2023,Liu2021,Gersten2013}. 
Recent works have shown that orbital currents can be converted into spin currents through the SOC of the electrodes or substrates used in the experiments~\cite{go2020orbital,Ding2020,KimJ2023orbital}. 
This raises the question of how an electrical current can generate an orbital response without SOC, a central topic of orbitronics.

The orbital angular momentum of electrons has been investigated as a novel degree of freedom that can be manipulated, transported, and accumulated through a variety of mechanisms. 
One of these mechanisms is the orbital Hall effect (OHE), in which a charge current generates a transverse orbital current within a material, even in the absence of SOC. When SOC is present, part of this orbital current can be converted into a spin current~\cite{bernevig2005orbitronics,go2018intrinsic,jo2018gigantic,canonico2020orbital,Choi2023,Lyanlin2023,Sala2023}, providing a microscopic origin for the unexpectedly large spin Hall effect observed in several transition metals~\cite{kontani2009giant}. 
The OHE has also been linked to the emergence of orbital textures in momentum space, which allow it to arise even in centrosymmetric systems~\cite{go2018intrinsic,jo2018gigantic}. When inversion symmetry is broken, such orbital textures are also present~\cite{Go2017}, and an electric field induces a net orbital magnetization through the orbital Rashba--Edelstein effect (OREE)~\cite{Salemi2019,Johansson2021,ElHamdi2023}. 
The OREE thus provides a mechanism to generate orbital magnetization by means of electric currents. In chiral conductors, symmetry allows a longitudinal current-induced orbital polarization whose sign reverses between enantiomers~\cite{levitov1985}. In particular, in a helix the OREE gives rise to a longitudinal response, $E_z\rightarrow \delta\langle L_z\rangle$: since it couples a polar vector to an axial one, it is allowed only in the absence of mirror planes containing the helix axis, and it reverses sign with the chirality~\cite{levitov1985,Gobel2025helical}. This collinear response contrasts with the transverse response of the OREE in polar systems, where the orbital texture is of Rashba type and the induced orbital magnetization is perpendicular to the current~\cite{Gobel2025helical,johansson2024theory}. The chirality-induced OREE therefore shares the geometry of the CISS effect, in which the spin polarization is parallel to the transport direction and its sign is set by the handedness, making it a natural candidate for an orbital counterpart of CISS.

The orbital magnetization induced by electric fields in helical structures has been studied in chiral crystals such as Te and Se~\cite{Yoda2015,Yoda2018}, where its relation to the OREE was established. In helical crystals, density functional theory (DFT) calculations have revealed orbital textures driven by the chiral geometry~\cite{KimB2023chiralSe}, and a current-induced magnetization has been observed experimentally in Te~\cite{Furukawa2017,Calavalle2022}, a material with a chiral crystal structure.
In Ref.~\cite{Gobel2025helical}, the OAM and the OREE were studied in a helical structure with three sites per turn and a single $s$ orbital per site. 
Considering the interatomic contribution to the OAM, the authors showed that, even in the absence of SOC, $s$ orbitals give rise to a sizable interatomic OAM, and they derived analytical expressions for the corresponding OREE susceptibility. 

Subsequent work studied the OREE susceptibility in chiral and non-chiral carbon nanotubes, showing that the orbital response reverses with the chirality of the structure~\cite{gobel2025chirality}, and extended the analysis to $p$ orbitals in a three-orbital model of a single helix, where the radial--tangential coupling generates an orbital texture that is odd in momentum and an orbital Edelstein response in the absence of atomic SOC~\cite{Cordova2026}.
Beyond the orbital Rashba Edelstein response, chirality-induced orbital selectivity (CIOS) has also been reported in electron transport. Wavepacket simulations show that electrons traversing chiral media acquire a net OAM polarization, and that electrons carrying opposite OAM are spatially separated upon scattering from a corrugated surface~\cite{Chen2025}. A related mechanism has been identified in three-dimensional chiral potentials, where a coupling between the axial linear momentum and the OAM produces a sizable orbital selectivity that reverses with the handedness of the potential; in the presence of spin-OAM correlations, this mechanism can also induce spin selectivity~\cite{Cho2026}.

In the present work, we study the orbital Rashba Edelstein effect in a helical chain described by an $sp^3$ Slater-Koster tight-binding model without spin--orbit coupling, and compute the OREE susceptibility, the conductivity, and the charge-to-orbital conversion efficiency $\eta_{zz}^{\rm orb}$ within semiclassical Boltzmann theory. Including the $s$ orbital together with the three $p$ orbitals allows us to identify the effective $p_x$--$p_y$ couplings mediated by the $s$ and $p_z$ orbitals and to quantify their effect on the orbital response. We analyze how the susceptibility depends on the number of atoms per turn, the helical pitch and radius, the Slater--Koster bonding energies, the on-site energy difference $\Delta_{sp}$, and the temperature. Finally, we derive closed-form expressions for a minimal $\{p_x,p_y\}$ model and identify the hopping $t_{xy}$ as a necessary ingredient of the orbital selectivity. Regarding the orbital angular momentum itself, in crystals it comprises an intra-atomic contribution, associated with the gyration of the electronic wave packet around the nuclei, and an interatomic contribution, associated with its gyration within the unit cell; both can be treated on equal footing within the modern theory of orbital magnetization~\cite{Pezo2022,Pezo2023,Cysne2022}. Here, we compute the intra-atomic contribution within the atom-centered approximation, so the quantity computed is the current-induced, intra-atomic OAM accumulation within the semiclassical (intraband) approximation. This contribution couples directly to the atomic spin--orbit interaction $\lambda\,\mathbf{L}\cdot\mathbf{S}$, which is expected to convert the chirality-induced orbital polarization into a spin polarization at the electrodes~\cite{go2020orbital,Adhikari2023}; moreover, in the context of the orbital Hall effect, the intra-atomic contribution has been shown to be more robust against disorder than the interatomic one~\cite{Pezo2023}. 


\section{Model and numerical results}
\label{Sec:theory&model}

    \subsection{Model Hamiltonian}
    \label{SubSec:model_Hamiltonian}
\begin{figure}
        \centering
        \includegraphics[width=1\linewidth]{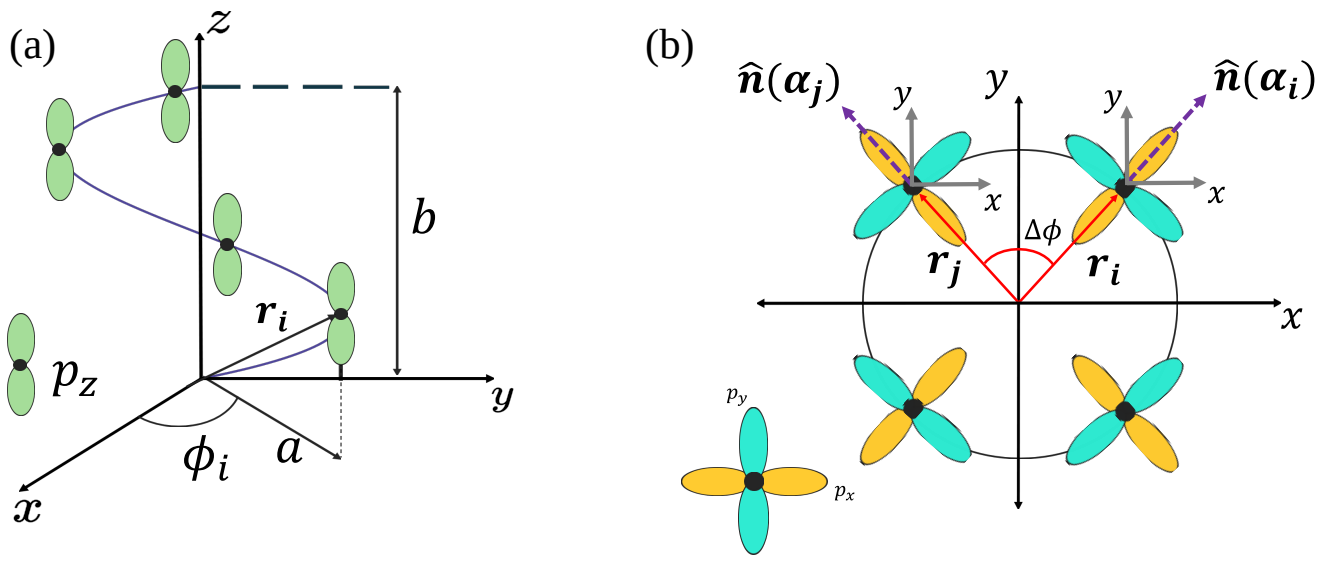}
        \caption{(a) Helical geometry of the atomic chain only the $p_z$ orbitals are drawn for clarity. The helix is parametrized by its radius $a$, pitch $b$, and the angular coordinate $\phi_i$ of the $i$-th atom, whose position is given by the vector $\mathbf{r}_i$. (b) In-plane projection of the ring of $p_x$ and $p_y$ orbitals. Neighboring atoms $i$ and $j$, located at $\mathbf{r}_i$ and $\mathbf{r}_j$, are separated by an angle $\Delta\phi=\phi_j-\phi_i$. Each site carries a local orbital frame $\mathbf{\hat{n}}(\alpha_i)$, rotated according to its angular position along the ring.}
        \label{fig:1}
    \end{figure}

    We define the helical model in the basis of four orbitals, $\{s, p_x, p_y, p_z\}$, at each site of the helix. The position of the $i$-th atom is
    \begin{equation}
    \mathbf{r}_i = a\cos(i\,\Delta\phi)\,\hat{\mathbf e}_x
                 + a\sin(i\,\Delta\phi)\,\hat{\mathbf e}_y
                 + i\,\Delta z\,\hat{\mathbf e}_z,
    \label{eq:position}
    \end{equation}
where $a$ is the radius of the helix, $\Delta z = b/N$ is the rise per atom along the helix axis, $b$ is the pitch, and $N$ is the number of atoms per turn. The handedness is set by the sign of the angular step, $\Delta\phi = \pm 2\pi/N$. A right-handed (left-handed) helix is described by $\Delta\phi > 0$ ($\Delta\phi < 0$), as shown in Fig.~\ref{fig:1}(a). Since $\Delta z > 0$ for both handednesses, the two enantiomers are mirror images of each other under a reflection through a plane containing the helix axis; the direction of the applied axial field is held fixed when comparing them. In the absence of SOC, spin enters only through the degeneracy factor $g_s=2$ in the transport equations.
    The real-space Hamiltonian reads

    \begin{equation}
        H = \sum_{i,\alpha}\varepsilon_{\alpha}\, c_{i\alpha}^{\dagger} c_{i\alpha}
        + \sum_{\langle i,j\rangle,\,\alpha,\beta} \left[t_{ij}^{\alpha\beta}\, c_{i\alpha}^{\dagger} c_{j\beta} + \text{h.c.} \right],
    \end{equation}
    where $\varepsilon_{\alpha}$ represents the on-site energy of the $\alpha$ orbital at site $i$, $t^{\alpha\beta}_{ij}$ is the transfer integral from orbital $\beta$ at site $j$ to orbital $\alpha$ at site $i$.
 
    The sum $\langle i,j\rangle$ is restricted to nearest-neighbor sites.
    To determine the hopping amplitudes that depend on the relative orientation between neighboring orbitals, we adopt the Slater-Koster approximation \cite{varela2016effective,ando2000spin,geyer2019chirality,mendieta2026transport,montanes2024magnetic,pastawski2026spin,kato2026inter}
    
    \begin{align}
    \label{eq:2}
        &t_{ij}^{\alpha\beta}=\mathcal{A}\;  V_{\alpha\beta}^\sigma(r_{ij}) + \mathcal{B}\; V_{\alpha\beta}^\pi(r_{ij}), \nonumber \\
        &V_{\alpha\beta}^{\sigma(\pi)}(r_{ij}) = \kappa_{\alpha \beta}^{\sigma(\pi)} \frac{\hbar^2}{m_e r_{ij}^2},
    \end{align}
    with
    \begin{align}
    \label{eq:3}
        &\mathcal{A} = (\hat{\mathbf r}_{ij}\cdot\hat{\mathbf n}_{i\alpha})(\hat{\mathbf r}_{ij}\cdot\hat{\mathbf n}_{j\beta}), \nonumber \\
        &\mathcal{B} = \hat{\mathbf n}_{i\alpha}\cdot\hat{\mathbf n}_{j\beta}-\mathcal{A}, 
    \end{align}
    where $V_{\alpha\beta}^{\sigma\,(\pi)}(r_{ij})$ is the transfer integral between nearest-neighbor atoms, evaluated using Harrison's formula \cite{harrison1989electronic}, and $\kappa_{\alpha\beta}^{\sigma(\pi)}$ are the universal dimensionless constants of Harrison's parameterization \cite{varela2016effective,harrison1989electronic},
    $\mathbf{\hat{n}}_{i\alpha}$ denotes the orientation of orbital $\alpha$ at site $i$, and $\hat{\mathbf r}_{ij}=(\mathbf r_j-\mathbf r_i)/r_{ij}$ is the unit vector along the bond, directed from site $i$ to site $j$, $r_{ij}=\vert \mathbf{r}_i-\mathbf{r}_j \vert$, as illustrated in Fig.~\ref{fig:1}(b).
    The orbital orientations in this system can be written as: $\mathbf{\hat{n}}_{i,p_x}=\cos\phi_i \hat{\bf e}_{x}+\sin\phi_i \hat{\bf e}_{y}$, $\mathbf{\hat{n}}_{i,p_y}=-\sin\phi_i \hat{\bf e}_{x}+\cos\phi_i \hat{\bf e}_{y}$, and $\mathbf{\hat{n}}_{i,p_z}=\hat{\bf e}_{z}$, and Eq.~(\ref{eq:3}) is used for the $p$--$p$ elements.
    Since an $s$ orbital has no orientation, the $s$--$p$ elements are fixed by the Slater--Koster rule that the direction cosine is taken from the $s$ atom towards the $p$ atom. With the bond direction defined above, this gives
    \begin{equation}
        t^{s\beta}_{ij}=\big(\hat{\mathbf r}_{ij}\cdot\hat{\mathbf n}_{j\beta}\big)V^{\sigma}_{sp},
        \qquad
        t^{\alpha s}_{ij}=-\big(\hat{\mathbf r}_{ij}\cdot\hat{\mathbf n}_{i\alpha}\big)V^{\sigma}_{sp},
        \label{eq:sp}
    \end{equation}
    with $\alpha,\beta\in\{p_x,p_y,p_z\}$. Note that $\hat{\mathbf n}_{i,p_x}$ and $\hat{\mathbf n}_{i,p_y}$ define a local frame that rotates with the site: $p_x$ points along the radial direction and $p_y$ along the tangential direction of the helix at site $i$ (we keep the labels $p_x$ and $p_y$ for simplicity), while $p_z$ is parallel to the helix axis. In this frame all bonds are equivalent, so the hopping matrix between consecutive sites is the same along the whole chain.
    Since the local orbitals at site $i$ are obtained from the global ones by a rotation by $\phi_i$ about the $z$ axis, which commutes with $L_z$, the matrix of $L_z$ is the same in both frames, $L_z\ket{p_x}=i\hbar\ket{p_y}$, $L_z\ket{p_y}=-i\hbar\ket{p_x}$, and $L_z\ket{p_z}=L_z\ket{s}=0$. 
    Hence $\langle L_z\rangle$ does not depend on this choice of frame.
    
    We take $\varepsilon_p=0$ as the energy reference and $\varepsilon_s=-8.85$~eV~\cite{harrison1989electronic}, so that $\Delta_{sp}\equiv\varepsilon_p-\varepsilon_s=8.85$~eV.

To exploit the screw symmetry of the helix, we work in a local frame that rotates with each site. In this frame all $N$ atoms of a turn are equivalent and every nearest-neighbor bond is described by the same hopping block $T$, so the helix can be treated as a one-dimensional chain with a single atom per unit cell instead of a supercell containing a full turn~\cite{White,BARROS2006261,Damnjanovi}. The Bloch Hamiltonian then decouples into $N$ independent $4\times4$ blocks,
\begin{equation}
    H_\ell(k)=H_0 + T\,e^{i\kappa_\ell(k)}+T^{\dagger}e^{-i\kappa_\ell(k)},
    \label{eq:H_block}
\end{equation}
where $H_0$ contains the on-site energies and $\kappa_\ell(k)=\Delta z\;k + \Delta\phi \;\ell$, with $\ell=0,1,\dots,N-1$. Here $\Delta z=b/N$ is the rise per atom along the helix axis and $\Delta\phi=\phi_j-\phi_i$ is the angular separation between neighboring atoms.
The handedness of the helix enters only through the sign of $\Delta\phi$, and is therefore encoded in the Slater--Koster hoppings that are odd functions of $\Delta\phi$, namely $t_{ij}^{sp_y}$, $t_{ij}^{p_xp_y}$ and $t_{ij}^{p_yp_z}$, which change sign when the handedness is reversed.

    To illustrate the physical consequences of this chirality-dependent Hamiltonian, we diagonalize it for a helical lattice with $N = 6$ atoms per unit cell, radius $a = 11.85~\text{\AA}$, and pitch $b = 34~\text{\AA}$; it gives $V_{ss}^{\sigma}=-61.8$, $V_{sp}^{\sigma}=81.3$, $V_{pp}^{\sigma}=143.1$, and $V_{pp}^{\pi}=-35.8$~meV. These values follow from extrapolating Harrison's formula and they should therefore be regarded as phenomenological parameters. They are of the same order as the effective $p$--$p$ hoppings used in tight-binding descriptions of DNA~\cite{varela2016effective,Cordova2026}.
    
\begin{figure}
        \centering
        \includegraphics[width=1\linewidth]{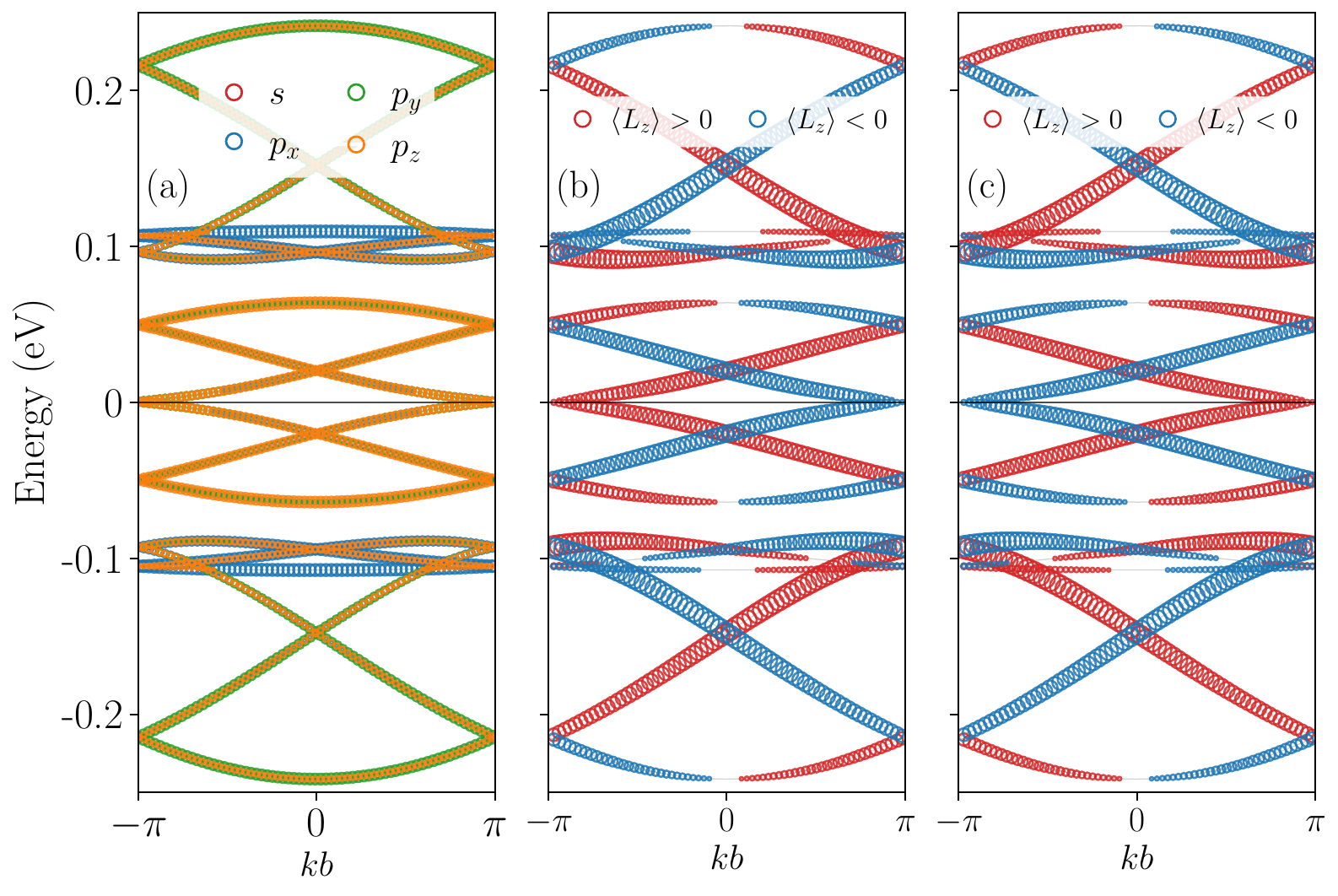}
        \caption{
        Band structure and OAM texture of the helical chain with $N=6$, $a=11.85$~\AA, $b=34$~\AA. 
        (a) Energy bands as a function of $k b$. 
        The area of each circle is proportional to the weight of the $s$ (red), $p_x$ (blue), $p_y$ (green), and $p_z$ (orange) orbitals in the corresponding eigenstate, so bands with mixed character show overlapping circles. 
        (b) Same bands for the right-handed helix ($\Delta\phi>0$), colored by the sign of $\langle L_z\rangle$ (red: positive; blue: negative), with circle area proportional to $|\langle L_z\rangle|$. 
        (c) Same as (b) for the left-handed helix ($\Delta\phi<0$): the bands are unchanged, while the orbital angular momentum texture is reversed.}
        \label{fig:2}
    \end{figure}

    Figure~\ref{fig:2}(a) shows the band structure of the helical lattice, with the weight of each atomic orbital indicated by the size of the symbols. The outermost bands, at the lowest and highest energies, are dominated by hybridized $p_y$--$p_z$ orbitals, the bands around $\pm 0.1$~eV have predominantly $p_x$ character, and the states closest to zero energy are mainly of $p_z$ character, hybridized with $p_x$ and $p_y$.
    The $s$ orbitals form a narrow, nearly pure band around $-8.85$~eV, well separated from the $p$ manifold, so that their weight in the $p$ bands is negligible. 
    Figures~\ref{fig:2}(b) and (c) display the resulting momentum-space orbital textures, $\langle L_z\rangle$, for the right- and left-handed helices, respectively. These textures originate from the chiral interatomic couplings $t_{ij}^{\alpha\beta}$ and are reversed when the handedness of the helix is inverted. A finite $\langle L_z\rangle$ requires a complex superposition of the $p_x$ and $p_y$ orbitals. Consequently, the $s$ and $p_z$ orbitals do not carry orbital angular momentum along $z$ themselves; however, they can mediate it through the couplings $t_{ij}^{p_xp_z}$, $t_{ij}^{p_yp_z}$, $t_{ij}^{sp_x}$, and $t_{ij}^{sp_y}$, which generate effective chiral couplings between the $p_x$ and $p_y$ orbitals.
    
    Reversing the sign of $\Delta\phi$ - i.e., the helix chirality - reverses the sign of the orbital texture throughout the spectrum, directly linking it to the CISS effect and suggesting an analogous CIOS mechanism for OAM.
    
    Because the Hamiltonian contains neither spin-orbit coupling nor magnetic fields and all hoppings are real, it is time-reversal symmetric, $H(-k)=H^{*}(k)$. 
    Since $L_z$ is purely imaginary in the real orbital basis, this implies $\langle L_z\rangle_n(-k)=-\langle L_z\rangle_n(k)$, as seen in Figs.~\ref{fig:2}(b) and \ref{fig:2}(c). 
    The texture therefore averages to zero over the Brillouin zone, and there is no net OAM in equilibrium. 
    An electric field along $z$, however, shifts the occupation between $k$ and $-k$. 
    Because both $\langle L_z\rangle_n(k)$ and the band velocity are odd in $k$, their product survives the integration over the Brillouin zone, giving rise to the orbital Rashba Edelstein effect discussed next.

    \subsection{Orbital Rashba Edelstein Susceptibility}
    \label{SubSec:Orbital_Edelstein_Susceptibility}

    We describe the response to a static and uniform electric field $\mathcal{E}_z$ applied along the helix axis using the semiclassical Boltzmann transport equation in the constant relaxation-time approximation.
    To linear order, the field shifts the occupation of each band and generates a nonequilibrium OAM per unit length, $\delta\langle L_z\rangle=\chi_{zz}^{\rm orb}\,\mathcal{E}_z$, which defines the orbital Edelstein susceptibility~\cite{cysne2021orbital,go2020orbital,go2020theory,cysne2025orbitronics,johansson2024theory}
    \begin{equation}
        \begin{split}
            \chi_{zz}^{\rm orb}= \frac{e\tau g_s}{2\pi}\sum_n \int_{BZ} &dk\, \frac{\partial f^0(E_{n,k})}{\partial E}  \\ &\times \langle \Psi_{n,k}|L_z|\Psi_{n,k}\rangle \langle \Psi_{n,k}|v_k|\Psi_{n,k}\rangle,
        \end{split}
        \label{eq:chi}
    \end{equation}
    where $e$ is the electron charge, $g_s$ the spin degeneracy, $\tau$ is the relaxation time, $f^0$ is the Fermi--Dirac distribution at temperature $T$ and Fermi energy $E_F$, and $|\Psi_{n,k}\rangle$ is the Bloch eigenstate of band $n$, with energy $E_{n,k}$ and $v_k$ is the velocity operator.
    The OAM operator is taken in the atom-centered approximation, and it is expressed in units of $\hbar$; since $\delta\langle L_z\rangle$ is defined per unit length of the helix, $\chi_{zz}^{\rm orb}$ is naturally expressed in units of $e\tau$.
    For a field along the helix axis, the screw symmetry of the chain, a rotation by $\Delta\phi$ combined with a translation by $\Delta z$, makes the transverse components $\delta\langle L_x\rangle$ and $\delta\langle L_y\rangle$ cancel over each turn, so $\chi_{zz}^{\rm orb}$ is the only nonzero component \cite{Salemi2019,levitov1985,Yoda2015}.

  Eq.~(\ref{eq:chi}) contains the intraband, or Fermi-surface, contribution: the field redistributes electrons within each band. Within the same semiclassical approach, the charge conductivity along the helix axis, defined by $j_z=\sigma_{zz}\,\mathcal{E}_z$, where $j_z$ is the total current carried by the chain, so that $\sigma_{zz}$ is a one-dimensional conductivity, reads~\cite{kittel1976introduction,grosso2013solid,ashcroft1976solid}
    \begin{equation}
    \label{eq:conductivity}
        \sigma_{zz}=-\frac{e^2\tau g_s}{2\pi}\sum_n\int_{BZ} dk\, \frac{\partial f^0(E_{n,k})}{\partial E} \langle \Psi_{n,k}|v_k|\Psi_{n,k}\rangle^2.
    \end{equation}
    Equations~(\ref{eq:chi}) and (\ref{eq:conductivity}) share the same Fermi-surface structure and differ only in the quantity being averaged: $\langle L_z\rangle\langle v_k\rangle$ for $\chi_{zz}^{\rm orb}$ and $\langle v_k\rangle^2$ for $\sigma_{zz}$. Within the constant relaxation-time approximation, their ratio is therefore independent of $\tau$~\cite{johansson2024theory}. We define
    \begin{equation}
    \label{eq:eta}
        \eta_{zz}^{\rm orb}\equiv\frac{\chi_{zz}^{\rm orb}}{\sigma_{zz}}.
    \end{equation}
    Physically, $\eta_{zz}^{orb}$ quantifies how efficiently charge transport is converted into orbital angular momentum accumulation, independently of the magnitude of the current itself. 
    The conversion ratio is independent of the common relaxation time $\tau$ within the constant-relaxation-time approximation and is determined solely by the correlation between the OAM $\langle L_z\rangle$ and the band velocity $\langle v_k\rangle$ across the Fermi surface.

    The ratio $\eta_{zz}^{\rm orb}$ plays the role of the charge-to-spin conversion efficiencies used in spintronics. Its closest analogue is the efficiency of the spin Rashba Edelstein effect, the current-induced spin density per unit current density, which in the Rashba model with a constant relaxation time is likewise independent of $\tau$~\cite{johansson2024theory}. The spin Hall angle, $\theta_{\rm SH}=\sigma_{yx}^s/\sigma_{xx}$~\cite{sinova2015spin,farzaneh2020intrinsic,chen2025helicity,da2022spin,wang2014determination,mosendz2010quantifying}, is a related measure, but it is dimensionless because it compares two currents, whereas $\eta_{zz}^{\rm orb}$ compares an accumulation with a current.

    \subsection{Chirality-dependent orbital response}
    \label{SubSec:chirality_response}
\begin{figure}[h]
        \centering
        \includegraphics[width=1\linewidth]{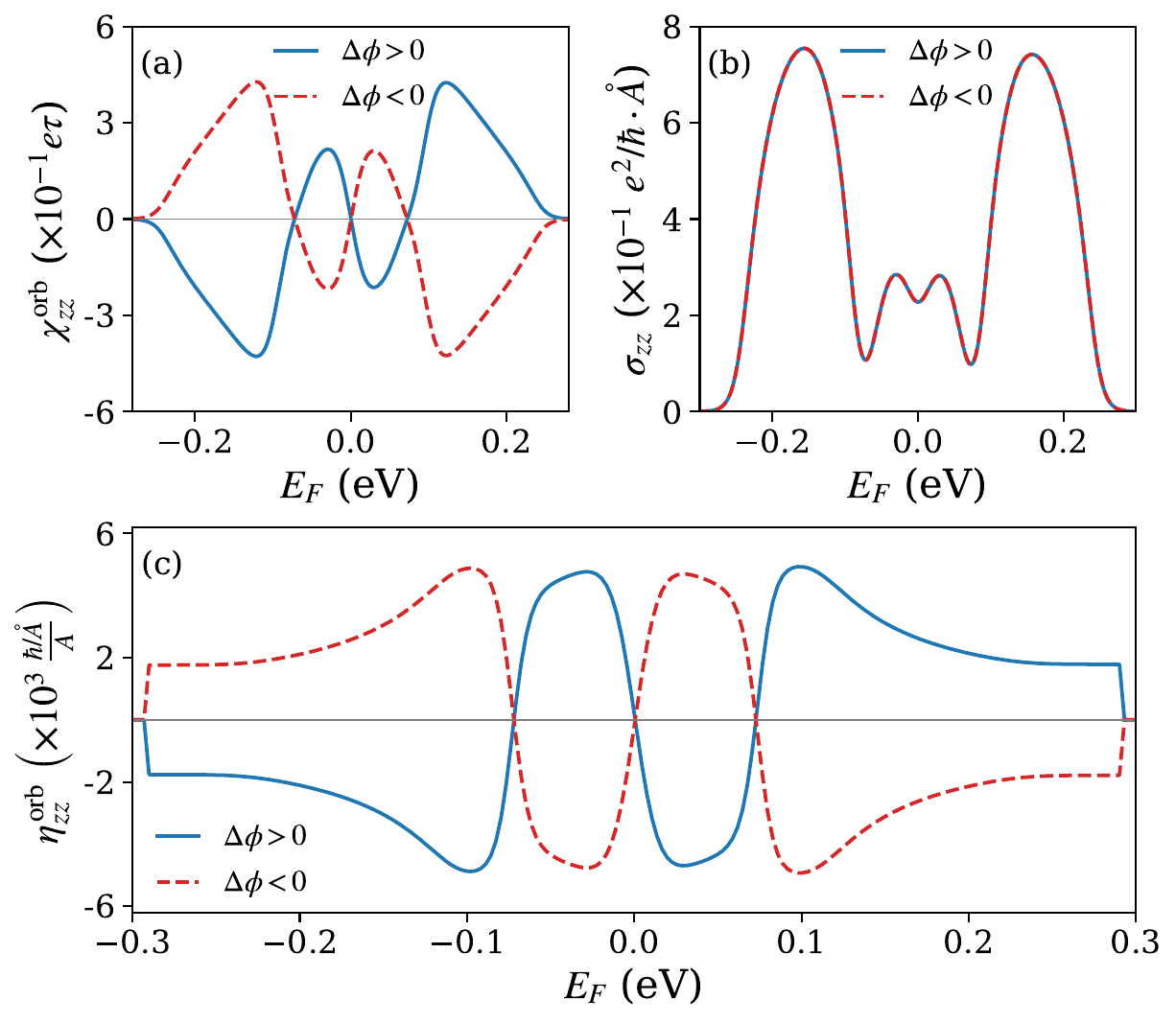}
        \caption{
        Chirality dependence of the orbital and charge responses as functions of the Fermi energy $E_F$, for the right-handed ($\Delta\phi>0$, solid blue) and left-handed ($\Delta\phi<0$, dashed red) helices. 
        (a) Orbital Edelstein susceptibility $\chi_{zz}^{\rm orb}$. 
        (b) Electrical conductivity $\sigma_{zz}$ with $\tau=1$~fs. 
        (c) Conversion ratio $\eta_{zz}^{\rm orb}=\chi_{zz}^{\rm orb}/\sigma_{zz}$. 
        Parameters as in Sec.~\ref{SubSec:model_Hamiltonian}, with $T=100$~K.}
        \label{fig:3}
    \end{figure}

    Fig.~\ref{fig:3} shows the orbital Rashba Edelstein susceptibility, the conductivity, and their ratio as functions of $E_F$ for both handednesses, obtained from Eqs.~(\ref{eq:chi})--(\ref{eq:eta}). 
    The orbital response is odd under reversal of handedness, $\chi_{zz}^{\rm orb}(-\Delta\phi)=-\chi_{zz}^{\rm orb}(\Delta\phi)$ [see Fig.~\ref{fig:3}(a)], whereas the conductivity is even, $\sigma_{zz}(-\Delta\phi)=\sigma_{zz}(\Delta\phi)$ [see Fig.~\ref{fig:3}(b)]. 
    Both relations are required by symmetry: the two enantiomers are related by a mirror reflection through a plane containing the helix axis, under which $\mathcal{E}_z$ and $j_z$ are unchanged while $L_z$ changes sign. 
    The numerical results satisfy these relations exactly, which also provides a consistency check of the implementation. Both quantities vanish inside the gaps of the band structure, where only thermally activated states contribute. 
    Since, at low temperature, Eq.~\eqref{eq:chi} reduces to a sum of $-{\rm sgn}(v)\langle L_z\rangle$ over the Fermi points, the sign of each peak of $\chi_{zz}^{\rm orb}$ is set by the OAM of the right-moving states at the Fermi level, which can be read off the texture in Fig.~\ref{fig:2}(b).
    
    The ratio $\eta_{zz}^{\rm orb}$, shown in Fig.~\ref{fig:3}(c), has the same chirality dependence, $\eta_{zz}^{\rm orb}(-\Delta\phi)=-\eta_{zz}^{\rm orb}(\Delta\phi)$. 
Because $\sigma_{zz}$ varies strongly with $E_F$, $\eta_{zz}^{\rm orb}$ is not a rescaled copy of $\chi_{zz}^{\rm orb}$: 
in our calculation, its largest values occur close to the peaks of $\chi_{zz}^{\rm orb}$, while near the band edges it approaches a plateau of about one third of its maximum. 
This plateau should not be read as a generic divergence. 
A vanishing velocity and a finite orbital moment of a single state at a band extremum do not, by themselves, enhance the ratio: both Fermi points emerging from the extremum contribute, with opposite velocities, so the constant part of their OAM cancels in $\chi_{zz}^{\rm orb}$, and the behavior of $\eta_{zz}^{\rm orb}$ near each edge depends on how $\langle L_z\rangle_n$ varies across the extremum.

The chirality-odd orbital response, accompanied by a chirality-even conductivity, is the orbital Edelstein manifestation of CIOS in our model~\cite{gobel2025chirality}:  a charge current along the helix generates an OAM whose sign is fixed by the handedness. In the following subsection, we examine how the geometric and electronic parameters of the helix control this response.

\subsection{Geometric, electronic, and temperature dependence}

\begin{figure}
    \centering
    \includegraphics[width=1\linewidth]{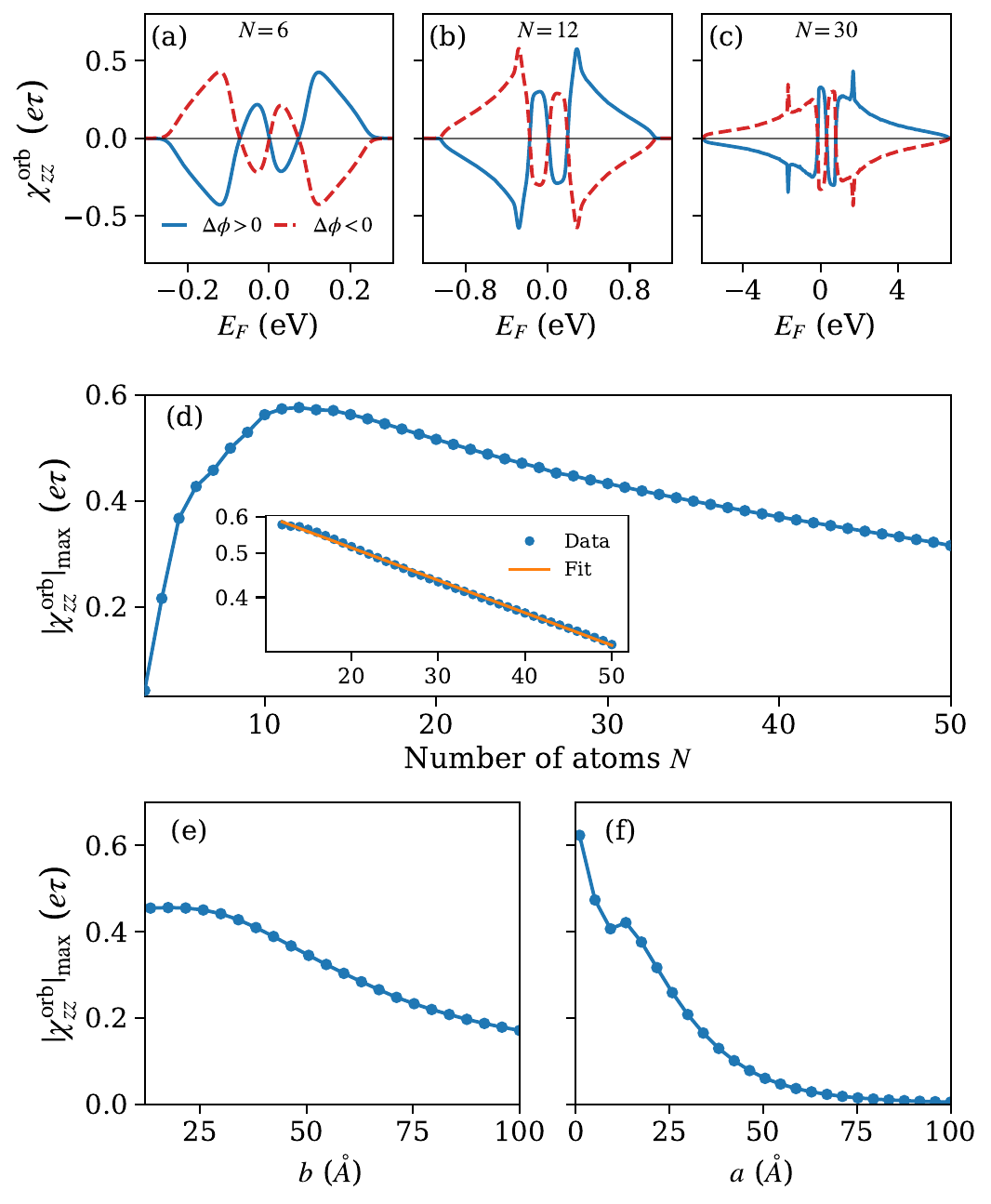}
    \caption{Orbital Edelstein susceptibility for different values of $N$. The right-handed helix is shown in blue (solid line) and the left-handed helix in red (dashed line) throughout. (a) Orbital susceptibility for $N=6$. (b) Orbital susceptibility for $N=12$. (c) Orbital susceptibility for $N=30$. (d) $|\chi_{zz}^{\rm orb}|_{\rm max}$ for different values of $N$; the inset shows an exponential fit over the range $N=12$--$50$. (e) $|\chi_{zz}^{\rm orb}|_{\rm max}$ as a function of the helical pitch $b$, with the radius $a$ fixed at its reference value.
 (f) $|\chi_{zz}^{\rm orb}|_{\rm max}$ as a function of the helical radius $a$ with the pitch $b$ fixed at its reference value.}
    \label{fig:4}
\end{figure}

We first consider the dependence on the number of atoms per turn, $N$. Figures~\ref{fig:4}(a)--(c) show the orbital susceptibility for helices with $N=6$, $12$, and $30$. The response is relatively small for $N=6$, increases for $N=12$, and decreases again for $N=30$. To clarify this non-monotonic behavior, Fig.~\ref{fig:4}(d) shows the maximum orbital susceptibility, $\vert\chi_{zz}^{\rm orb}\vert_{\max}$, over the wider range $3\le N\le 50$. The orbital response increases with $N$, reaches its maximum at $N=12$, and decreases for larger $N$. We restrict the analysis to $N\le 50$, for which the nearest-neighbor distance remains larger than a typical C--C bond length ($\simeq 1.42$~\AA; at $N=50$, $r_{ij}\simeq1.64$~\AA), so that the Harrison parameterization is not pushed below the bond lengths for which it was designed. The range $12\le N\le 50$, corresponding to helices with many sites per turn, as found in large helical macromolecules, is shown in the inset of Fig.~\ref{fig:4}(d), together with an exponential fit that describes the decrease over this interval:

\begin{equation}
\label{eq:8}
    |\chi_{zz}^{\rm orb}|_{\rm max}\approx 0.7113e^{-N/61.2} \quad [e\tau]
\end{equation}

While Eq.~(\ref{eq:8}) fits the orbital response well at large $N$, it fails to capture the behavior at small $N$. For large values of $N$, increasing the number of sites per turn reduces both the angular spacing $|\Delta\phi|\propto N^{-1}$ and the interatomic distance $|{\bf r_{ij}}| \propto N^{-1}$, and the Harrison's parameters scale as $V_{\alpha \beta}^{\sigma (\pi)}\propto N^2$, as a result the response therefore reflects the combined changes in orbital orientation and Harrison's parameters. The exponential fit Eq.~\eqref{eq:8} describes the decrease over the displayed interval.

Keeping the number of atoms per turn fixed at $N=6$, we next examine the role of the helical geometry. Fig.~\ref{fig:4}(e) and (f) show the orbital Edelstein susceptibility as a function of the helical pitch and radius, respectively. In both cases, $|\chi_{zz}^{\rm orb}|_{\max}$, which is the same for both handednesses, decreases as the helix becomes more extended. For the pitch variation at fixed radius, $a=11.85$~\AA, Fig.~\ref{fig:4}(e), the response increases slightly as the pitch is reduced, since the atoms come closer together and the couplings between atomic orbitals become stronger. We note, however, that our model includes only nearest-neighbor couplings along the strand. For small pitches, the distance between atoms in consecutive turns becomes comparable to, or even shorter than, the nearest-neighbor distance, so that couplings beyond nearest neighbors are expected to contribute significantly to the orbital response in this regime; in the limit $b\to0$ the sites of consecutive turns coincide and the model is no longer meaningful. For the radius variation, Fig.~\ref{fig:4}(f), the response is not monotonic, it shows a shallow local minimum around $a\approx7$--$9$~\AA\  and decreases for larger radii, where the atoms are farther apart. For small radii the response approaches its maximum, with the hopping $t_{xz}$ which grows linearly with $a$ in the small-radius limit. For reference, B-DNA, one of the helical molecules most commonly studied in CISS experiments, has a pitch of about $34$~\AA\ and about ten base pairs per turn \cite{DickersonR1982,MANDELKERN1981153}; the reference geometry used here adopts the B-DNA pitch but is not intended as a model of DNA.


\begin{figure}
    \centering
    \includegraphics[width=1\linewidth]{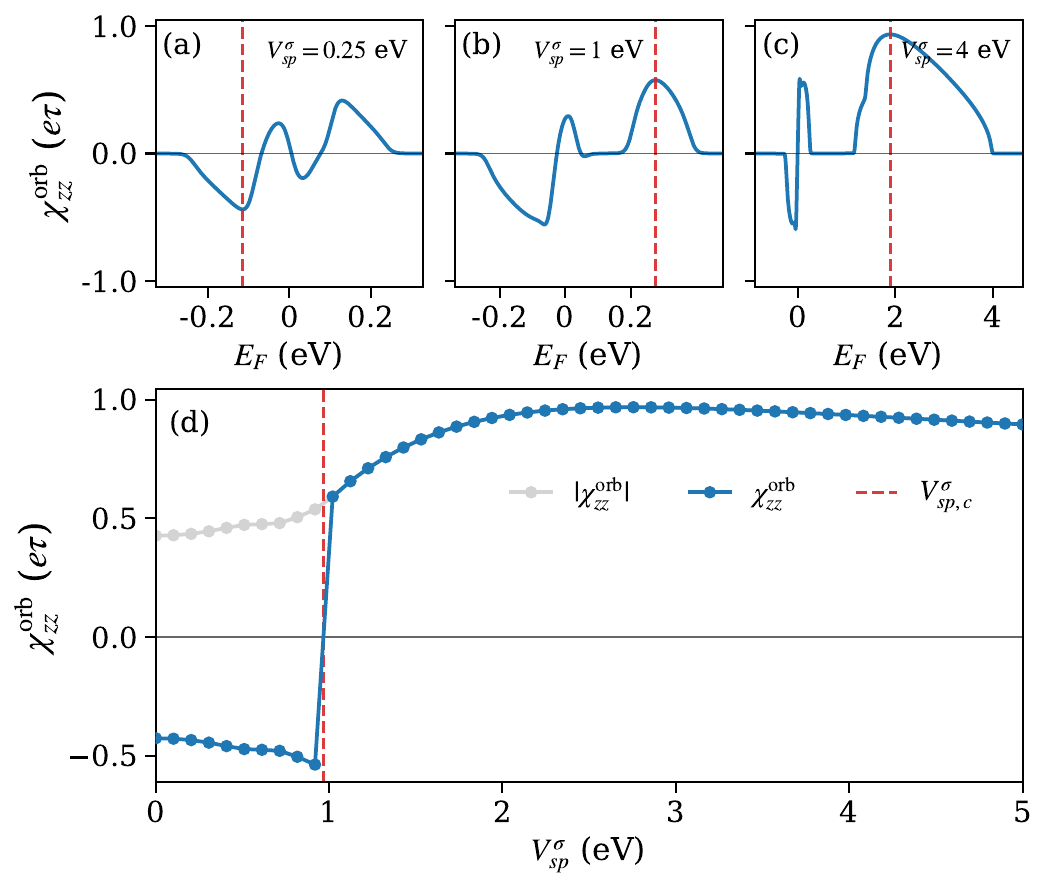}
    \caption{Orbital Edelstein susceptibility of a right-handed helix for different values of $V_{sp}^\sigma$. {(a)} $V_{sp}^\sigma=0.25$ eV. {(b)} $V_{sp}^\sigma=1.00$ eV. {(c)} $V_{sp}^\sigma=4.0$ eV. {(d)} Maxima of the orbital susceptibility as a function of $V_{sp}^\sigma$ (blue) together with its absolute value (gray); the red line marks the crossing energy $V_{sp,c}^\sigma=0.968$ eV.}
    \label{fig:5}
\end{figure}

We now turn to the role of the Slater-Koster bonding energies, $V_{\alpha\beta}^{\sigma(\pi)}$, which offer direct insight into the microscopic origin of the orbital response. Fixing $N=6$, $a=11.85$~\AA, and $b=34$~\AA, we compute the orbital susceptibility of a right-handed helix while treating $V_{sp}^{\sigma}$ as a free parameter. Panels (a)--(c) of Fig.~\ref{fig:5} correspond to $V_{sp}^{\sigma}=0.25$, $1.00$, and $4.0$~eV, compared to the Harrison value of $0.08$~eV for this geometry. The maximum magnitude of the response increases with $V_{sp}^{\sigma}$. For the largest coupling, the dominant extremum reverses sign and shifts to higher Fermi energies, as the hybridization with the $s$ orbitals pushes the upper edge of the $p$ bands to higher energies. 

This trend is summarized in Fig.~\ref{fig:5}(d), which shows the maximum OREE susceptibility as a function of $V_{sp}^{\sigma}$. The response is smallest when the $s$ and $p$ orbitals are decoupled and grows with increasing bonding energy. For the Harrison value ($0.08$~eV) the response is practically identical to that of decoupled $s$ and $p$ orbitals; appreciable changes appear only for $V_{sp}^{\sigma}\gtrsim1$~eV, more than an order of magnitude above the Harrison value for this geometry. At $V_{sp,c}^{\sigma}=0.968$~eV, the signed maximum, defined as the value of $\chi_{zz}^{\rm orb}$ at its extremum of largest magnitude, switches sign [see Fig.~\ref{fig:5}(b)]. As for $\Delta_{sp}$ below, this is not a reversal of the response but an exchange of the dominant extremum. Accordingly, the absolute value, shown in gray, is continuous; it increases up to $V_{sp}^{\sigma}\approx3$~eV and then decreases slightly. This shows that the main effect of $s$--$p$ bonding is to enhance the orbital susceptibility by generating effective virtual $p_x$--$p_y$ couplings mediated by the $s$ orbitals. For strong $s$--$p$ bonding, level repulsion with the $s$ band also reshapes the $p$ manifold, pushing its upper edge to higher energies, where the new dominant extremum emerges, as we show in the Fig.~\ref{fig:5}(c).

\begin{figure}[h]
    \centering
    \includegraphics[width=1\linewidth]{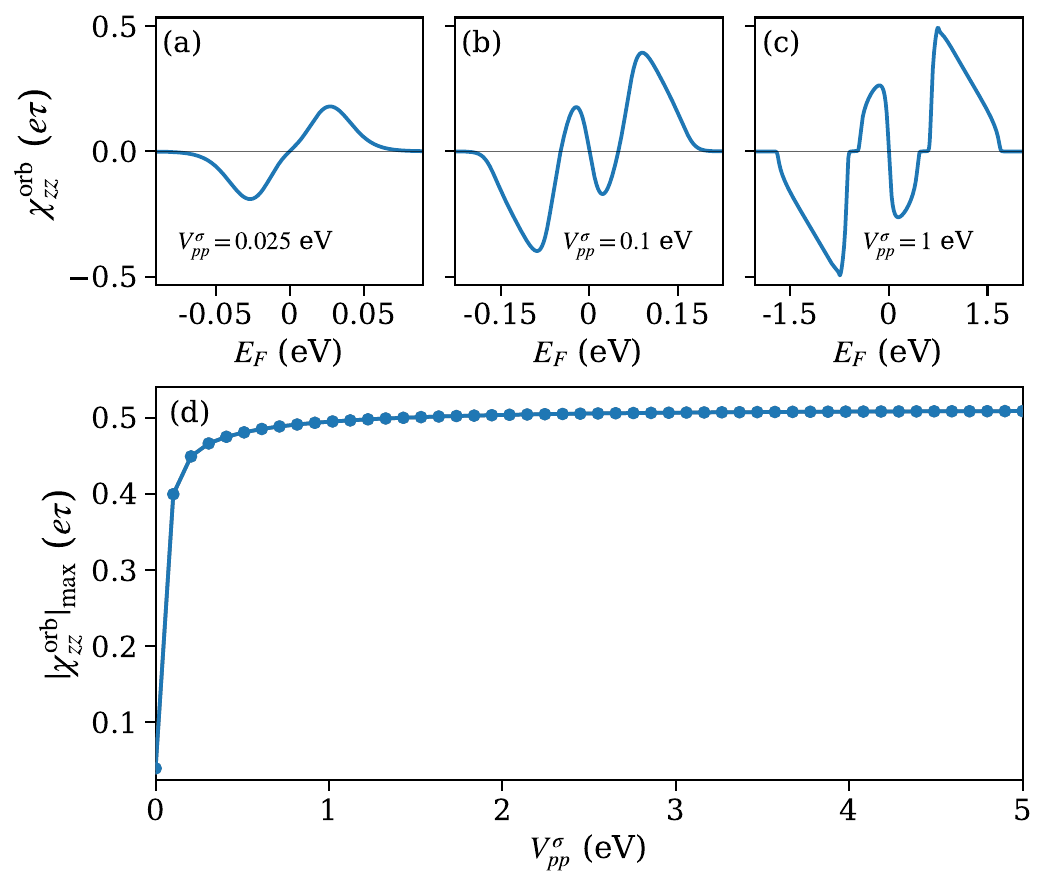}
    \caption{Orbital Edelstein susceptibility of a right-handed helix for different values of $V_{pp}^\sigma$. {(a)} $V_{pp}^\sigma=0.025$ eV. {(b)} $V_{pp}^\sigma=0.10$ eV. {(c)} $V_{pp}^\sigma=1.00$ eV. {(d)} Maxima of the orbital susceptibility as a function of $V_{pp}^\sigma$.}
    \label{fig:6}
\end{figure}

A second contribution comes from the $V_{pp}^{\sigma(\pi)}$ bonding energies, related here by $V_{pp}^{\pi}=-0.25\,V_{pp}^{\sigma}$. Increasing $V_{pp}^{\sigma}$ enhances the orbital response. Figs.~\ref{fig:6}(a)--(c), for $V_{pp}^{\sigma}=0.025$, $0.10$, and $1.00$~eV, show progressively larger peaks in the orbital susceptibility. In contrast to the variation with $V_{sp}^{\sigma}$, the curves are highly symmetric, with positive and negative peaks of equal magnitude. This trend is confirmed in Fig.~\ref{fig:6}(d), where the maximum orbital susceptibility is plotted as a function of $V_{pp}^{\sigma}$. The response is strongly suppressed at $V_{pp}^{\sigma}=0$, where the $p$ orbitals are coupled only indirectly through the $s$ orbitals, and it saturates at approximately $0.50\,e\tau$ for large $V_{pp}^{\sigma}$. The suppression is thermal in origin: without direct $p$--$p$ hopping, the bandwidth of the $p$ manifold $W$ is smaller than $k_BT$ at $T=100$~K, so thermal broadening averages out the structure of $\chi_{zz}^{\rm orb}(E_F)$. Since the orbital response is odd in $\Delta\phi$ (Fig.~\ref{fig:3}), the results for the left-handed helix, not shown, are obtained by reversing the sign of those in Figs.~\ref{fig:5} and~\ref{fig:6}.

\begin{figure}
    \centering
    \includegraphics[width=1\linewidth]{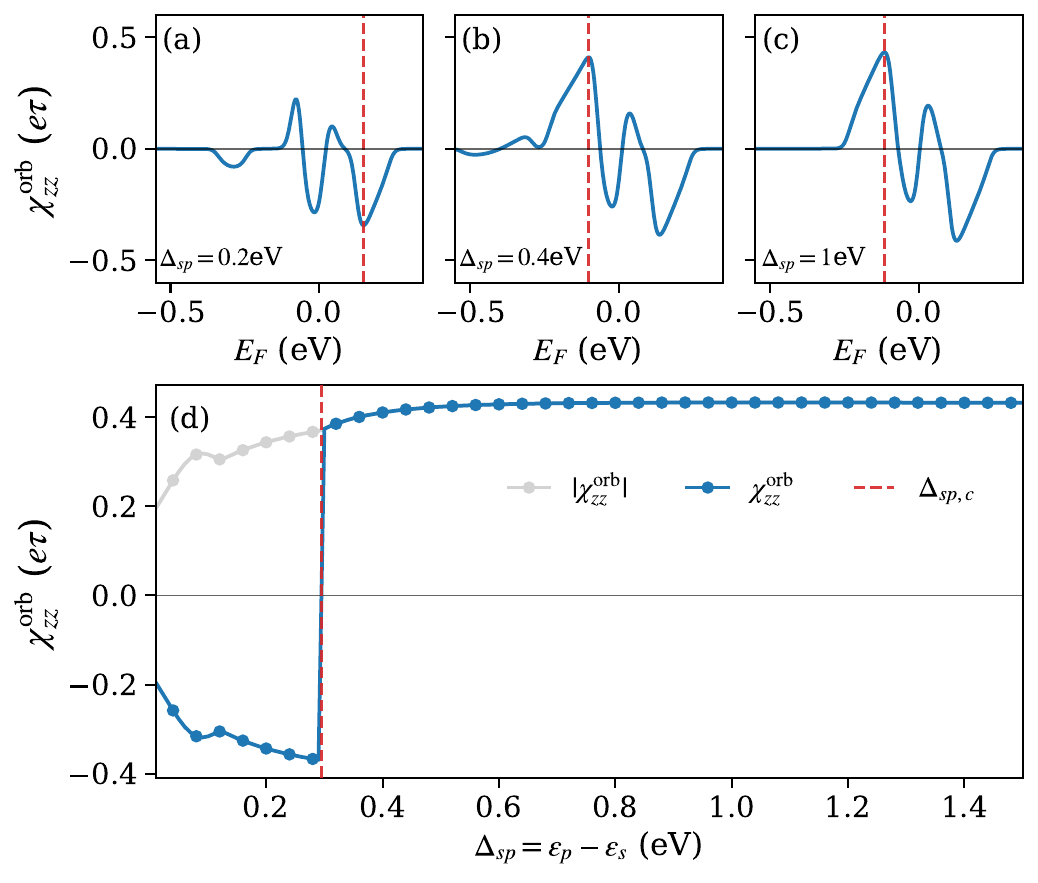}
    \caption{Orbital Edelstein susceptibility as a function of the on-site energy difference $\Delta_{sp}=\epsilon_p-\epsilon_s$ for a right-handed helix. (a)--(c) $\chi_{zz}^{\rm orb}$ as a function of the Fermi energy for $\Delta_{sp}=0.2$, $0.4$, and $1.0$~eV, respectively. (d) Signed maximum of the orbital susceptibility (blue) and its magnitude $|\chi_{zz}^{\rm orb}|_{\max}$ (gray) as a function of $\Delta_{sp}$. The vertical dashed line indicates $\Delta_{sp,c}=0.295$~eV, at which the dominant extremum switches from the negative to the positive peak.}
    \label{fig:_7}
\end{figure}

Both $V_{sp}^{\sigma}$ and $V_{pp}^{\sigma(\pi)}$ depend on the atomic species and on the interatomic distance. Within our $sp^3$ model, the $p$-$p$ coupling controls the orbital response by setting the bandwidth of the $p$ manifold, whereas the $s$-$p$ coupling modifies it through effective couplings mediated by the $s$ orbitals. Keeping the Harrison parameters fixed for a helix with $N=6$, $a=11.85$~\AA, and $b=34.0$~\AA, we next examine the effect of the on-site energies through their difference, $\Delta_{sp}=\epsilon_p-\epsilon_s$. Figures~\ref{fig:_7}(a)--(c) show the orbital susceptibility of the right-handed helix for $\Delta_{sp}=0.2$, $0.4$, and $1.0$~eV. For small $\Delta_{sp}$, where the $s$ and $p$ levels are nearly degenerate, the dominant peak of $\chi_{zz}^{\rm orb}$ is negative, whereas for larger $\Delta_{sp}$ the positive peak becomes dominant. This trend is summarized in Fig.~\ref{fig:_7}(d), which shows the signed maximum of the orbital susceptibility and its magnitude as a function of $\Delta_{sp}$. The crossover occurs at $\Delta_{sp,c}=0.295$~eV, above which the positive peak exceeds the negative one, as shown in Figs.~\ref{fig:_7}(a)--(c). Rather than a reversal of the response, this reflects a change in which of the two competing extrema dominates. For large $\Delta_{sp}$, the $s$ and $p$ orbitals barely hybridize, and the bonding energy $V_{sp}^{\sigma}$ is too small to generate appreciable virtual $p_x$--$p_y$ couplings that enhance the orbital response. Conversely, for small $\Delta_{sp}$, the $s$ band lies within the energy window of the $p$ bands, leading to a strong hybridization between $s$ and $p$ states. Since the $s$ orbitals carry no OAM, the OAM of the system originates entirely from the $p$ orbitals, and this hybridization dilutes it, reducing the orbital response. As a result, the magnitude of the response increases with $\Delta_{sp}$ and saturates at approximately $0.44\,e\tau$ once the $s$ and $p$ orbitals are decoupled.

\begin{figure}
    \centering
    \includegraphics[width=1\linewidth]{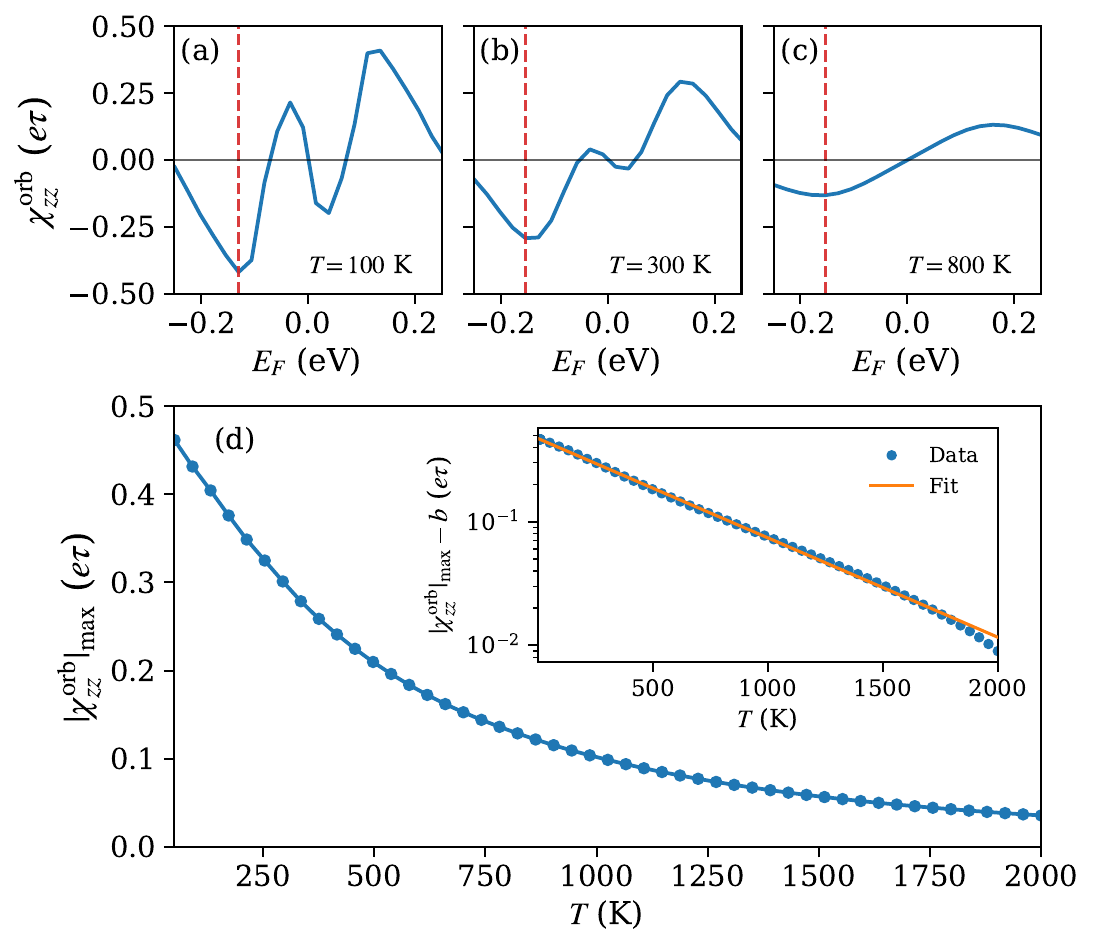}
    \caption{Orbital Edelstein susceptibility of a right-handed helix at different temperatures. {(a)} $T=100$ K. {(b)} $T=300$ K. {(c)} $T=800$ K. {(d)} Maxima of the orbital susceptibility as a function of temperature; the inset shows a fit of the form $\chi=ae^{-T/T^*}+c$ over the range $T=1$--$2000$~K.}
    \label{fig:7}
\end{figure}

A further control parameter is temperature, whose effect we include here only through the derivative of the Fermi--Dirac distribution. Figs.~\ref{fig:7}(a)--(c) show the orbital response of a right-handed helix at $T=100$, $300$, and $800$~K. Increasing the temperature reduces and smooths out the peaks of the orbital response, with neighboring peaks merging and losing amplitude as $T$ grows. This trend is quantified in Fig.~\ref{fig:7}(d), which shows the absolute value of the maximum orbital response as a function of temperature: the orbital response decreases as the temperature increases. To characterize this trend, we fit the data with an exponential function, shown in the inset of Fig.~\ref{fig:7}(d). The data approximately follow
\begin{equation}
\label{eq:9}
    |\chi_{zz}^{\rm orb}(T)|_{\max}\approx 0.4825\,e^{-T/512.10\,{\rm K}}+0.0306\quad [e\tau].
\end{equation}

Equation~(\ref{eq:9}) is strictly valid only within the fitted range; above $\sim1500$~K the data fall slightly below the fit. At the lowest temperature computed ($T=1$~K) the response reaches $0.51\,e\tau$. Within the present model, thermal broadening reduces the response but
does not eliminate it at room temperature, which suggests this orbital phenomena could be experimentally accessible under ambient conditions.

\section{Analytical minimal model for the orbital Edelstein susceptibility}

To gain analytical insight into the chirality-driven orbital response, we construct a minimal tight-binding model of a helix in the $\{p_x,p_y\}$ basis, discarding the $s$ and $p_z$ orbitals. This reduction isolates the essential mechanism of the effect. The Bloch Hamiltonian from the Eq.~\eqref{eq:H_block} with the submatrix:

\begin{equation}
    H_0 = \begin{pmatrix}
        \epsilon_p & 0 \\
        0 & \epsilon_p
    \end{pmatrix}, \qquad {T}= \begin{pmatrix}
        t_{xx} & t_{xy} \\ -t_{xy} & t_{yy}
    \end{pmatrix},
\end{equation}

where $\epsilon_p$ is the on-site energy of the $p$ orbitals and $t_{xx}$, $t_{yy}$, and $t_{xy}$ are the Slater--Koster overlaps of Ref.~\cite{varela2016effective}:

\begin{align}
    &t^{xx}_{ij}=\frac{|{\bf {r}_{ij}}|^2 V_{pp}^\pi\cos \Delta\phi-4a^2\sin^4(\Delta\phi/2)\,(V_{pp}^\sigma-V_{pp}^\pi) }{|{\bf {r}_{ij}}|^2},\label{eq:xx}\\
    &t^{yy}_{ij}=\frac{|{\bf {r}_{ij}}|^2 V_{pp}^\pi\cos \Delta\phi+a^2\sin^2\Delta\phi\,(V_{pp}^\sigma-V_{pp}^\pi) }{|{\bf {r}_{ij}}|^2},\label{eq:yy}\\
    &t^{xy}_{ij}=\frac{|{\bf {r}_{ij}}|^2 V_{pp}^\pi+2a^2\sin^2(\Delta\phi/2)\,(V_{pp}^\sigma-V_{pp}^\pi) }{|{\bf {r}_{ij}}|^2}\,\sin(\phi_i-\phi_j),\label{eq:xy} \\
    &|{\bf {r}_{ij}}|^2=4a^2\sin^2(\Delta\phi/2)+(b\Delta\phi/2\pi)^2,\label{eq:R}
\end{align}

with $\Delta\phi=2\pi/N$. Among these, $t^{xy}_{ij}$ plays a distinguished role, it is the only antisymmetric term and the only one that changes sign with $\Delta\phi$, so it directly encodes the chirality of the helix. In contrast, $t^{xx}_{ij}$ and $t^{yy}_{ij}$ describe the overlaps between orbitals of the same type and are independent of the chirality, while Eq.~\eqref{eq:R} gives the nearest-neighbor distance, through which the helical geometry enters all the hoppings. The band structure is:

\begin{equation}
\label{eq:Ebands}
\begin{split}
    E_{\ell,s}=\epsilon_p+&(t_{xx}+t_{yy})\cos \kappa_\ell \\
    &+ s\sqrt{(t_{xx}-t_{yy})^2\cos^2\kappa_\ell + 4t_{xy}^2\sin^2\kappa_\ell}.
\end{split}
\end{equation}

In this model, $s=\pm$ represent the two energy bands for each site and $\ell=0,\cdots,N-1$. The eigenstates can be obtained analytically,

\begin{equation}
    |\Psi\rangle_{\ell,s}=\frac{1}{\sqrt{2R_\ell(R_\ell - s\Delta_\ell)}}\begin{pmatrix}
        \beta_\ell \\ -is(R_\ell- s\Delta_\ell)
    \end{pmatrix},
\end{equation}

where $\beta_\ell=2t_{xy}\sin\kappa_\ell$, $\Delta_\ell=(t_{xx}-t_{yy})\cos\kappa_\ell$, and $R_\ell=\sqrt{\Delta_\ell^2+\beta_\ell^2}$. From these eigenstates, the OAM is

\begin{equation}
    \langle L_z\rangle_{\ell,s} = -s\,\hbar\,\frac{2t_{xy}\sin \kappa_\ell}{\sqrt{(t_{xx}-t_{yy})^2\cos^2\kappa_\ell+4t_{xy}^2\sin^2\kappa_\ell}}. \label{eq:OAM}
\end{equation}

The orbital angular momentum in Eq.~\eqref{eq:OAM} depends on the chirality through the overlap $t_{xy}$, reversing the chirality reverses the sign of the orbital texture, which reaches maximum values of $\pm\hbar$. Inserting this expression into Eq.~\eqref{eq:chi} and taking the low-temperature limit, $T\rightarrow 0$, the derivative of the Fermi--Dirac distribution reduces to a Dirac delta function, and the velocity enters only through its sign. The orbital Rashba Edelstein susceptibility then becomes

\begin{equation}
\label{eq:14}
    \chi_{zz}^{\rm orb}=-\frac{e\tau g_s}{2\pi\hbar} \sum_{\ell=0}^{N-1} \sum_{s=\pm}\sum_{\kappa_F} \mathrm{sgn}\big(v_{\ell,s}(\kappa_F)\big)\,\langle L_z(\kappa_F)\rangle_{\ell,s},
\end{equation}

where the last sum runs over the Fermi energies. This closed-form expression makes explicit that the OREE susceptibility inherits its chirality dependence directly from the coupling $t_{xy}$, which enters through the orbital texture $\langle L_z\rangle_{\ell,s}$. Reversing the chirality of the helix therefore reverses the sign of $\chi_{zz}^{\rm orb}$. This minimal model thus shows that, at least along $\hat{z}$, a finite coupling $t_{xy}$ between the $p_x$ and $p_y$ orbitals is necessary for an orbital response. However, a finite $t_{xy}$ is not sufficient: the response also requires $t_{xx}\neq t_{yy}$ and $t_{xx}+t_{yy}\neq0$. For $t_{xx}=t_{yy}$, which occurs only for $a=0$, the Hamiltonian commutes with $L_z$ and each $L_z$ sector forms a single band whose contributions cancel, whereas for $t_{xx}+t_{yy}=0$ the bands become symmetric about $\kappa_\ell=\pi/2$, as discussed below for $N=4$.

\begin{figure}
    \centering
    \includegraphics[width=1\linewidth]{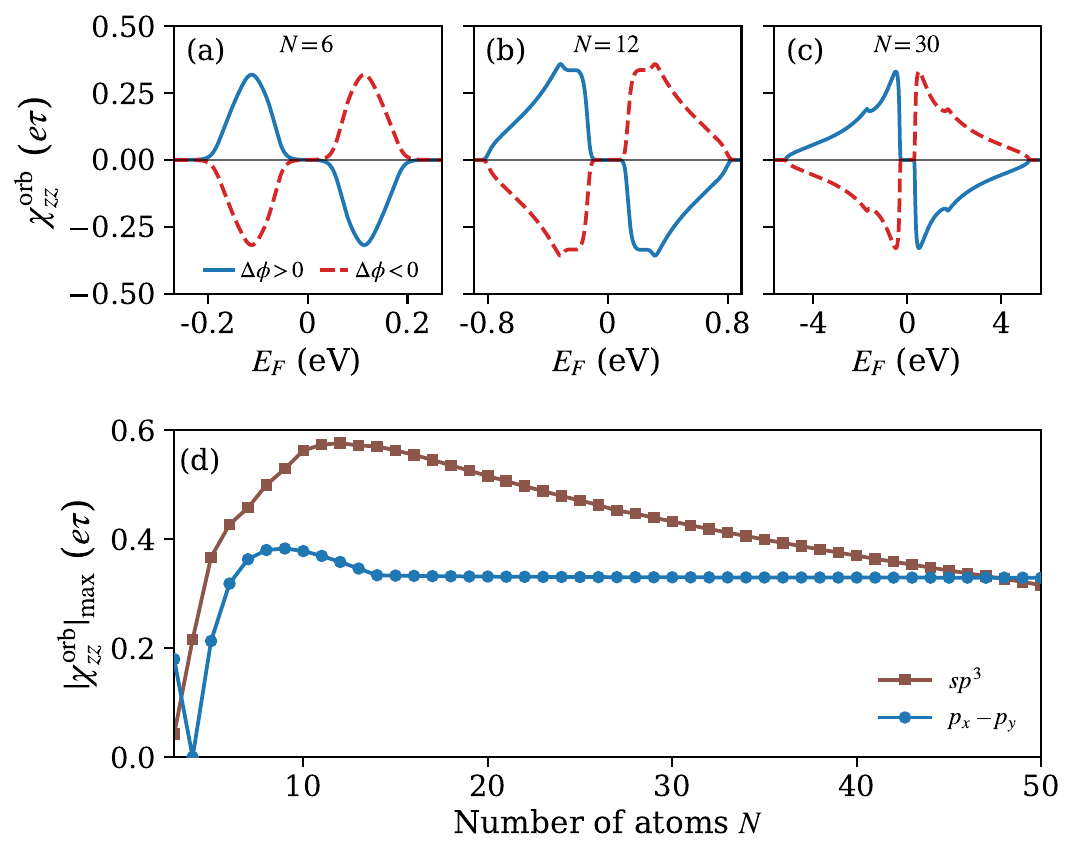}
    \caption{Orbital Edelstein susceptibility of the minimal $\{p_x,p_y\}$ model obtained from the analytical expression of Eq.~(\ref{eq:14}), at $T=100$~K for a helix with $a=11.85$~\AA\ and $b=34.0$~\AA, with the Harrison parameters recalculated for each number of atoms per turn $N$. (a)--(c) $\chi_{zz}^{\rm orb}$ as a function of the Fermi energy for $N=6$, $12$, and $30$, respectively; solid blue and dashed red curves correspond to $\Delta\phi>0$ and $\Delta\phi<0$. (d) Maximum magnitude $|\chi_{zz}^{\rm orb}|_{\max}$ of the right-handed helix as a function of $N$ for the minimal $p_x$--$p_y$ model (blue circles), compared with the full $sp^3$ model computed numerically (brown squares) from Eq.~(\ref{eq:chi}) at $T=100$~K.}
    \label{fig:8}
\end{figure}

Figure~\ref{fig:8} shows the OREE susceptibility obtained from Eq.~(\mbox{\ref{eq:14}}). Panels (a)--(c) display the orbital response for $N=6$, $12$, and $30$, demonstrating that the response reverses sign with the chirality of the helix. Compared with Figs.~\ref{fig:4}(a)--(c), the analytical minimal model exhibits only two well-defined peaks of equal magnitude, whereas the full $sp^3$ model shows additional intermediate peaks arising from the effective couplings mediated by the $s$ and $p_z$ orbitals. To capture the trend with the number of atoms, Fig.~\ref{fig:8}(d) shows the orbital susceptibility as a function of $N$. For the analytical model, the orbital response vanishes at $N=4$. In this case, $\Delta\phi=\pi/2$ and $t_{xx}+t_{yy}=0$ for any radius and pitch, while the interorbital hopping $t_{xy}$ remains finite. As a result, the band structure becomes symmetric about $\kappa_\ell=\pi/2$, and the Fermi points come in pairs, located symmetrically about $\kappa_\ell=\pi/2$, with opposite velocities and the same OAM. Their contributions to the orbital Edelstein susceptibility therefore cancel exactly, at any temperature. In the full model, this cancellation does not occur, because hybridization with the $p_z$ orbitals breaks this symmetry of the bands, and the response remains finite at $N=4$. For larger $N$ at fixed $a$ and $b$, the response of the minimal model does not vanish, even though $\Delta\phi\to0$. Over the range considered, the maximal susceptibility of the minimal model approaches approximately $0.33\,e\tau$.

\section{Conclusions}
\label{Sec:conclusions}
We have investigated the orbital Rashba-Edelstein effect in helical
chains using an $sp^3$ Slater-Koster tight-binding model without
spin-orbit coupling. An electric field along the helix induces an
atomic orbital angular momentum whose sign reverses with the
handedness, whereas the electrical conductivity remains unchanged.
This response provides an orbital counterpart to the longitudinal
polarization associated with CISS. The charge-to-orbital conversion
ratio follows the main features of the orbital susceptibility,
with its largest values close to the peaks of
$\chi_{zz}^{\rm orb}$.

The response depends on both the helical geometry and the electronic
structure. Its magnitude varies nonmonotonically with the number of
sites per turn, reflecting the combined changes in orbital orientation
and hopping amplitudes. The $p$--$p$ bonding energies set the bandwidth
and therefore the sensitivity of the response to thermal broadening.
Removing direct $p$--$p$ hopping strongly suppresses the response at
the reference temperature, while increasing these couplings leads to
an approximately saturated susceptibility. Hybridization with the
additional orbitals modifies both the orbital character and the
dispersion of the bands. The contribution of the energetically
separated $s$ states is small at the reference parameters, but becomes
appreciable for stronger $s$--$p$ coupling or smaller level separation.
The response remains finite at room temperature for the parameters
considered; its thermal robustness in specific molecules will depend
on their electronic energy scales.

The analytical $\{p_x,p_y\}$ model clarifies the conditions required
for the orbital Rashba--Edelstein response. The chirality-dependent
hopping $t_{xy}$ is necessary but not sufficient: for four sites per
turn, a symmetry of the reduced Hamiltonian produces an exact
cancellation between states with equal orbital moments and opposite
velocities. Hybridization with the $p_z$ orbitals removes this
cancellation in the full $sp^3$ model. Together, these results show
that current-induced orbital polarization depends not only on the
presence of chiral inter-orbital coupling, but also on the symmetries
and hybridization of the electronic states.

\begin{acknowledgments}
The authors acknowledge Joaquin Fernandez-Rossier for useful discussions.
TGR acknowledges CNPq (Grant No 305013/2024-6) FAPERJ (Grant No E-26/200.511/2026) and National Institute of Science and Technology on Nanocarbon and 2D Materials (CNPq). 
TGR and KJUV acknowledge support from the EIC Pathfinder OPEN grant 101129641 “OBELIX”. 
RJV acknowledge for financial support the European Union's Horizon Europe research and innovation programme under the Marie Sk{\l}odowska-Curie, Grant No.~101226840 "ORBIS" (with DOI identifier: https://doi.org/10.3030/101226840).

\end{acknowledgments}

\bibliography{ref}

\begin{thebibliography}{77}%
\makeatletter
\providecommand \@ifxundefined [1]{%
 \@ifx{#1\undefined}
}%
\providecommand \@ifnum [1]{%
 \ifnum #1\expandafter \@firstoftwo
 \else \expandafter \@secondoftwo
 \fi
}%
\providecommand \@ifx [1]{%
 \ifx #1\expandafter \@firstoftwo
 \else \expandafter \@secondoftwo
 \fi
}%
\providecommand \natexlab [1]{#1}%
\providecommand \enquote  [1]{``#1''}%
\providecommand \bibnamefont  [1]{#1}%
\providecommand \bibfnamefont [1]{#1}%
\providecommand \citenamefont [1]{#1}%
\providecommand \href@noop [0]{\@secondoftwo}%
\providecommand \href [0]{\begingroup \@sanitize@url \@href}%
\providecommand \@href[1]{\@@startlink{#1}\@@href}%
\providecommand \@@href[1]{\endgroup#1\@@endlink}%
\providecommand \@sanitize@url [0]{\catcode `\\12\catcode `\$12\catcode `\&12\catcode `\#12\catcode `\^12\catcode `\_12\catcode `\%12\relax}%
\providecommand \@@startlink[1]{}%
\providecommand \@@endlink[0]{}%
\providecommand \url  [0]{\begingroup\@sanitize@url \@url }%
\providecommand \@url [1]{\endgroup\@href {#1}{\urlprefix }}%
\providecommand \urlprefix  [0]{URL }%
\providecommand \Eprint [0]{\href }%
\providecommand \doibase [0]{https://doi.org/}%
\providecommand \selectlanguage [0]{\@gobble}%
\providecommand \bibinfo  [0]{\@secondoftwo}%
\providecommand \bibfield  [0]{\@secondoftwo}%
\providecommand \translation [1]{[#1]}%
\providecommand \BibitemOpen [0]{}%
\providecommand \bibitemStop [0]{}%
\providecommand \bibitemNoStop [0]{.\EOS\space}%
\providecommand \EOS [0]{\spacefactor3000\relax}%
\providecommand \BibitemShut  [1]{\csname bibitem#1\endcsname}%
\let\auto@bib@innerbib\@empty
\bibitem [{\citenamefont {Ray}\ \emph {et~al.}(1999)\citenamefont {Ray}, \citenamefont {Ananthavel}, \citenamefont {Waldeck},\ and\ \citenamefont {Naaman}}]{ray1999asymmetric}%
  \BibitemOpen
  \bibfield  {author} {\bibinfo {author} {\bibfnamefont {K.}~\bibnamefont {Ray}}, \bibinfo {author} {\bibfnamefont {S.~P.}\ \bibnamefont {Ananthavel}}, \bibinfo {author} {\bibfnamefont {D.~H.}\ \bibnamefont {Waldeck}},\ and\ \bibinfo {author} {\bibfnamefont {R.}~\bibnamefont {Naaman}},\ }\bibfield  {title} {\bibinfo {title} {Asymmetric scattering of polarized electrons by organized organic films of chiral molecules},\ }\href {https://doi.org/10.1126/science.283.5403.814} {\bibfield  {journal} {\bibinfo  {journal} {Science}\ }\textbf {\bibinfo {volume} {283}},\ \bibinfo {pages} {814} (\bibinfo {year} {1999})}\BibitemShut {NoStop}%
\bibitem [{\citenamefont {G{\"o}hler}\ \emph {et~al.}(2011)\citenamefont {G{\"o}hler}, \citenamefont {Hamelbeck}, \citenamefont {Markus}, \citenamefont {Kettner}, \citenamefont {Hanne}, \citenamefont {Vager}, \citenamefont {Naaman},\ and\ \citenamefont {Zacharias}}]{gohler2011spin}%
  \BibitemOpen
  \bibfield  {author} {\bibinfo {author} {\bibfnamefont {B.}~\bibnamefont {G{\"o}hler}}, \bibinfo {author} {\bibfnamefont {V.}~\bibnamefont {Hamelbeck}}, \bibinfo {author} {\bibfnamefont {T.~Z.}\ \bibnamefont {Markus}}, \bibinfo {author} {\bibfnamefont {M.}~\bibnamefont {Kettner}}, \bibinfo {author} {\bibfnamefont {G.~F.}\ \bibnamefont {Hanne}}, \bibinfo {author} {\bibfnamefont {Z.}~\bibnamefont {Vager}}, \bibinfo {author} {\bibfnamefont {R.}~\bibnamefont {Naaman}},\ and\ \bibinfo {author} {\bibfnamefont {H.}~\bibnamefont {Zacharias}},\ }\bibfield  {title} {\bibinfo {title} {Spin selectivity in electron transmission through self-assembled monolayers of double-stranded dna},\ }\href {https://doi.org/10.1126/science.1199339} {\bibfield  {journal} {\bibinfo  {journal} {Science}\ }\textbf {\bibinfo {volume} {331}},\ \bibinfo {pages} {894} (\bibinfo {year} {2011})}\BibitemShut {NoStop}%
\bibitem [{\citenamefont {Kettner}\ \emph {et~al.}(2015)\citenamefont {Kettner}, \citenamefont {Gohler}, \citenamefont {Zacharias}, \citenamefont {Mishra}, \citenamefont {Kiran}, \citenamefont {Naaman}, \citenamefont {Fontanesi}, \citenamefont {Waldeck}, \citenamefont {Sek}, \citenamefont {Pawlowski},\ and\ \citenamefont {Juhaniewicz}}]{kettner2015spin}%
  \BibitemOpen
  \bibfield  {author} {\bibinfo {author} {\bibfnamefont {M.}~\bibnamefont {Kettner}}, \bibinfo {author} {\bibfnamefont {B.}~\bibnamefont {Gohler}}, \bibinfo {author} {\bibfnamefont {H.}~\bibnamefont {Zacharias}}, \bibinfo {author} {\bibfnamefont {D.}~\bibnamefont {Mishra}}, \bibinfo {author} {\bibfnamefont {V.}~\bibnamefont {Kiran}}, \bibinfo {author} {\bibfnamefont {R.}~\bibnamefont {Naaman}}, \bibinfo {author} {\bibfnamefont {C.}~\bibnamefont {Fontanesi}}, \bibinfo {author} {\bibfnamefont {D.~H.}\ \bibnamefont {Waldeck}}, \bibinfo {author} {\bibfnamefont {S.}~\bibnamefont {Sek}}, \bibinfo {author} {\bibfnamefont {J.}~\bibnamefont {Pawlowski}},\ and\ \bibinfo {author} {\bibfnamefont {J.}~\bibnamefont {Juhaniewicz}},\ }\bibfield  {title} {\bibinfo {title} {Spin filtering in electron transport through chiral oligopeptides},\ }\href {https://doi.org/10.1021/jp509974z} {\bibfield  {journal} {\bibinfo  {journal} {The Journal of Physical Chemistry C}\ }\textbf {\bibinfo {volume} {119}},\ \bibinfo {pages} {14542}
  (\bibinfo {year} {2015})}\BibitemShut {NoStop}%
\bibitem [{\citenamefont {Ravi}\ \emph {et~al.}(2013)\citenamefont {Ravi}, \citenamefont {Sowmiya},\ and\ \citenamefont {Karthikeyan}}]{ravi2013magnetoresistance}%
  \BibitemOpen
  \bibfield  {author} {\bibinfo {author} {\bibfnamefont {S.}~\bibnamefont {Ravi}}, \bibinfo {author} {\bibfnamefont {P.}~\bibnamefont {Sowmiya}},\ and\ \bibinfo {author} {\bibfnamefont {A.}~\bibnamefont {Karthikeyan}},\ }\bibfield  {title} {\bibinfo {title} {Magnetoresistance and spin-filtering efficiency of dna-sandwiched ferromagnetic nanostructures},\ }\href {https://doi.org/10.1142/S2010324713500033} {\bibfield  {journal} {\bibinfo  {journal} {SPIN}\ }\textbf {\bibinfo {volume} {03}},\ \bibinfo {pages} {1350003} (\bibinfo {year} {2013})}\BibitemShut {NoStop}%
\bibitem [{\citenamefont {Banerjee-Ghosh}\ \emph {et~al.}(2018)\citenamefont {Banerjee-Ghosh}, \citenamefont {Dor}, \citenamefont {Tassinari}, \citenamefont {Capua}, \citenamefont {Yochelis}, \citenamefont {Capua}, \citenamefont {Yang}, \citenamefont {Parkin}, \citenamefont {Sarkar}, \citenamefont {Kronik}, \citenamefont {Baczewski}, \citenamefont {Naaman},\ and\ \citenamefont {Paltiel}}]{BanerjeeGhosh2018}%
  \BibitemOpen
  \bibfield  {author} {\bibinfo {author} {\bibfnamefont {K.}~\bibnamefont {Banerjee-Ghosh}}, \bibinfo {author} {\bibfnamefont {O.~B.}\ \bibnamefont {Dor}}, \bibinfo {author} {\bibfnamefont {F.}~\bibnamefont {Tassinari}}, \bibinfo {author} {\bibfnamefont {E.}~\bibnamefont {Capua}}, \bibinfo {author} {\bibfnamefont {S.}~\bibnamefont {Yochelis}}, \bibinfo {author} {\bibfnamefont {A.}~\bibnamefont {Capua}}, \bibinfo {author} {\bibfnamefont {S.-H.}\ \bibnamefont {Yang}}, \bibinfo {author} {\bibfnamefont {S.~S.~P.}\ \bibnamefont {Parkin}}, \bibinfo {author} {\bibfnamefont {S.}~\bibnamefont {Sarkar}}, \bibinfo {author} {\bibfnamefont {L.}~\bibnamefont {Kronik}}, \bibinfo {author} {\bibfnamefont {L.~T.}\ \bibnamefont {Baczewski}}, \bibinfo {author} {\bibfnamefont {R.}~\bibnamefont {Naaman}},\ and\ \bibinfo {author} {\bibfnamefont {Y.}~\bibnamefont {Paltiel}},\ }\bibfield  {title} {\bibinfo {title} {Separation of enantiomers by their enantiospecific interaction with achiral magnetic substrates},\ }\href
  {https://doi.org/10.1126/science.aar4265} {\bibfield  {journal} {\bibinfo  {journal} {Science}\ }\textbf {\bibinfo {volume} {360}},\ \bibinfo {pages} {1331} (\bibinfo {year} {2018})}\BibitemShut {NoStop}%
\bibitem [{\citenamefont {Tassinari}\ \emph {et~al.}(2019)\citenamefont {Tassinari}, \citenamefont {Steidel}, \citenamefont {Paltiel}, \citenamefont {Fontanesi}, \citenamefont {Lahav}, \citenamefont {Paltiel},\ and\ \citenamefont {Naaman}}]{Tassinari2019}%
  \BibitemOpen
  \bibfield  {author} {\bibinfo {author} {\bibfnamefont {F.}~\bibnamefont {Tassinari}}, \bibinfo {author} {\bibfnamefont {J.}~\bibnamefont {Steidel}}, \bibinfo {author} {\bibfnamefont {S.}~\bibnamefont {Paltiel}}, \bibinfo {author} {\bibfnamefont {C.}~\bibnamefont {Fontanesi}}, \bibinfo {author} {\bibfnamefont {M.}~\bibnamefont {Lahav}}, \bibinfo {author} {\bibfnamefont {Y.}~\bibnamefont {Paltiel}},\ and\ \bibinfo {author} {\bibfnamefont {R.}~\bibnamefont {Naaman}},\ }\bibfield  {title} {\bibinfo {title} {Enantioseparation by crystallization using magnetic substrates},\ }\href {https://doi.org/10.1039/c9sc00663j} {\bibfield  {journal} {\bibinfo  {journal} {Chemical Science}\ }\textbf {\bibinfo {volume} {10}},\ \bibinfo {pages} {5246} (\bibinfo {year} {2019})},\ \Eprint {https://arxiv.org/abs/https://pubs.rsc.org/sc/article-pdf/10/20/5246/6898174/c9sc00663j.pdf} {https://pubs.rsc.org/sc/article-pdf/10/20/5246/6898174/c9sc00663j.pdf} \BibitemShut {NoStop}%
\bibitem [{\citenamefont {Ben~Dor}\ \emph {et~al.}(2017)\citenamefont {Ben~Dor}, \citenamefont {Yochelis}, \citenamefont {Radko}, \citenamefont {Vankayala}, \citenamefont {Capua}, \citenamefont {Capua}, \citenamefont {Yang}, \citenamefont {Baczewski}, \citenamefont {Parkin}, \citenamefont {Naaman},\ and\ \citenamefont {Paltiel}}]{BenDor2017}%
  \BibitemOpen
  \bibfield  {author} {\bibinfo {author} {\bibfnamefont {O.}~\bibnamefont {Ben~Dor}}, \bibinfo {author} {\bibfnamefont {S.}~\bibnamefont {Yochelis}}, \bibinfo {author} {\bibfnamefont {A.}~\bibnamefont {Radko}}, \bibinfo {author} {\bibfnamefont {K.}~\bibnamefont {Vankayala}}, \bibinfo {author} {\bibfnamefont {E.}~\bibnamefont {Capua}}, \bibinfo {author} {\bibfnamefont {A.}~\bibnamefont {Capua}}, \bibinfo {author} {\bibfnamefont {S.-H.}\ \bibnamefont {Yang}}, \bibinfo {author} {\bibfnamefont {L.~T.}\ \bibnamefont {Baczewski}}, \bibinfo {author} {\bibfnamefont {S.~S.~P.}\ \bibnamefont {Parkin}}, \bibinfo {author} {\bibfnamefont {R.}~\bibnamefont {Naaman}},\ and\ \bibinfo {author} {\bibfnamefont {Y.}~\bibnamefont {Paltiel}},\ }\bibfield  {title} {\bibinfo {title} {Magnetization switching in ferromagnets by adsorbed chiral molecules without current or external magnetic field},\ }\href {https://doi.org/10.1038/ncomms14567} {\bibfield  {journal} {\bibinfo  {journal} {Nature Communications}\ }\textbf {\bibinfo
  {volume} {8}},\ \bibinfo {pages} {14567} (\bibinfo {year} {2017})}\BibitemShut {NoStop}%
\bibitem [{\citenamefont {Dor}\ \emph {et~al.}(2013)\citenamefont {Dor}, \citenamefont {Yochelis}, \citenamefont {Mathew}, \citenamefont {Naaman},\ and\ \citenamefont {Paltiel}}]{Dor2013}%
  \BibitemOpen
  \bibfield  {author} {\bibinfo {author} {\bibfnamefont {O.~B.}\ \bibnamefont {Dor}}, \bibinfo {author} {\bibfnamefont {S.}~\bibnamefont {Yochelis}}, \bibinfo {author} {\bibfnamefont {S.~P.}\ \bibnamefont {Mathew}}, \bibinfo {author} {\bibfnamefont {R.}~\bibnamefont {Naaman}},\ and\ \bibinfo {author} {\bibfnamefont {Y.}~\bibnamefont {Paltiel}},\ }\bibfield  {title} {\bibinfo {title} {A chiral-based magnetic memory device without a permanent magnet},\ }\bibfield  {journal} {\bibinfo  {journal} {Nature Communications}\ }\textbf {\bibinfo {volume} {4}},\ \href {https://doi.org/10.1038/ncomms3256} {10.1038/ncomms3256} (\bibinfo {year} {2013})\BibitemShut {NoStop}%
\bibitem [{\citenamefont {Kim}\ \emph {et~al.}(2021)\citenamefont {Kim}, \citenamefont {Zhai}, \citenamefont {Lu}, \citenamefont {Pan}, \citenamefont {Xiao}, \citenamefont {Gaulding}, \citenamefont {Harvey}, \citenamefont {Berry}, \citenamefont {Vardeny}, \citenamefont {Luther},\ and\ \citenamefont {Beard}}]{Kim2021}%
  \BibitemOpen
  \bibfield  {author} {\bibinfo {author} {\bibfnamefont {Y.-H.}\ \bibnamefont {Kim}}, \bibinfo {author} {\bibfnamefont {Y.}~\bibnamefont {Zhai}}, \bibinfo {author} {\bibfnamefont {H.}~\bibnamefont {Lu}}, \bibinfo {author} {\bibfnamefont {X.}~\bibnamefont {Pan}}, \bibinfo {author} {\bibfnamefont {C.}~\bibnamefont {Xiao}}, \bibinfo {author} {\bibfnamefont {E.~A.}\ \bibnamefont {Gaulding}}, \bibinfo {author} {\bibfnamefont {S.~P.}\ \bibnamefont {Harvey}}, \bibinfo {author} {\bibfnamefont {J.~J.}\ \bibnamefont {Berry}}, \bibinfo {author} {\bibfnamefont {Z.~V.}\ \bibnamefont {Vardeny}}, \bibinfo {author} {\bibfnamefont {J.~M.}\ \bibnamefont {Luther}},\ and\ \bibinfo {author} {\bibfnamefont {M.~C.}\ \bibnamefont {Beard}},\ }\bibfield  {title} {\bibinfo {title} {Chiral-induced spin selectivity enables a room-temperature spin light-emitting diode},\ }\href {https://doi.org/10.1126/science.abf5291} {\bibfield  {journal} {\bibinfo  {journal} {Science}\ }\textbf {\bibinfo {volume} {371}},\ \bibinfo {pages} {1129}
  (\bibinfo {year} {2021})}\BibitemShut {NoStop}%
\bibitem [{\citenamefont {Hautzinger}\ \emph {et~al.}(2024)\citenamefont {Hautzinger}, \citenamefont {Pan}, \citenamefont {Hayden}, \citenamefont {Ye}, \citenamefont {Jiang}, \citenamefont {Wilson}, \citenamefont {Phillips}, \citenamefont {Dong}, \citenamefont {Raulerson}, \citenamefont {Leahy}, \citenamefont {Jiang}, \citenamefont {Blackburn}, \citenamefont {Luther}, \citenamefont {Lu}, \citenamefont {Jungjohann}, \citenamefont {Vardeny}, \citenamefont {Berry}, \citenamefont {Alberi},\ and\ \citenamefont {Beard}}]{Hautzinger2024}%
  \BibitemOpen
  \bibfield  {author} {\bibinfo {author} {\bibfnamefont {M.~P.}\ \bibnamefont {Hautzinger}}, \bibinfo {author} {\bibfnamefont {X.}~\bibnamefont {Pan}}, \bibinfo {author} {\bibfnamefont {S.~C.}\ \bibnamefont {Hayden}}, \bibinfo {author} {\bibfnamefont {J.~Y.}\ \bibnamefont {Ye}}, \bibinfo {author} {\bibfnamefont {Q.}~\bibnamefont {Jiang}}, \bibinfo {author} {\bibfnamefont {M.~J.}\ \bibnamefont {Wilson}}, \bibinfo {author} {\bibfnamefont {A.~J.}\ \bibnamefont {Phillips}}, \bibinfo {author} {\bibfnamefont {Y.}~\bibnamefont {Dong}}, \bibinfo {author} {\bibfnamefont {E.~K.}\ \bibnamefont {Raulerson}}, \bibinfo {author} {\bibfnamefont {I.~A.}\ \bibnamefont {Leahy}}, \bibinfo {author} {\bibfnamefont {C.-S.}\ \bibnamefont {Jiang}}, \bibinfo {author} {\bibfnamefont {J.~L.}\ \bibnamefont {Blackburn}}, \bibinfo {author} {\bibfnamefont {J.~M.}\ \bibnamefont {Luther}}, \bibinfo {author} {\bibfnamefont {Y.}~\bibnamefont {Lu}}, \bibinfo {author} {\bibfnamefont {K.}~\bibnamefont {Jungjohann}}, \bibinfo {author}
  {\bibfnamefont {Z.~V.}\ \bibnamefont {Vardeny}}, \bibinfo {author} {\bibfnamefont {J.~J.}\ \bibnamefont {Berry}}, \bibinfo {author} {\bibfnamefont {K.}~\bibnamefont {Alberi}},\ and\ \bibinfo {author} {\bibfnamefont {M.~C.}\ \bibnamefont {Beard}},\ }\bibfield  {title} {\bibinfo {title} {Room-temperature spin injection across a chiral perovskite/iii–v interface},\ }\href {https://doi.org/10.1038/s41586-024-07560-4} {\bibfield  {journal} {\bibinfo  {journal} {Nature}\ }\textbf {\bibinfo {volume} {631}},\ \bibinfo {pages} {307–312} (\bibinfo {year} {2024})}\BibitemShut {NoStop}%
\bibitem [{\citenamefont {Mtangi}\ \emph {et~al.}(2017)\citenamefont {Mtangi}, \citenamefont {Tassinari}, \citenamefont {Vankayala}, \citenamefont {Vargas~Jentzsch}, \citenamefont {Adelizzi}, \citenamefont {Palmans}, \citenamefont {Fontanesi}, \citenamefont {Meijer},\ and\ \citenamefont {Naaman}}]{Mtangi2017}%
  \BibitemOpen
  \bibfield  {author} {\bibinfo {author} {\bibfnamefont {W.}~\bibnamefont {Mtangi}}, \bibinfo {author} {\bibfnamefont {F.}~\bibnamefont {Tassinari}}, \bibinfo {author} {\bibfnamefont {K.}~\bibnamefont {Vankayala}}, \bibinfo {author} {\bibfnamefont {A.}~\bibnamefont {Vargas~Jentzsch}}, \bibinfo {author} {\bibfnamefont {B.}~\bibnamefont {Adelizzi}}, \bibinfo {author} {\bibfnamefont {A.~R.~A.}\ \bibnamefont {Palmans}}, \bibinfo {author} {\bibfnamefont {C.}~\bibnamefont {Fontanesi}}, \bibinfo {author} {\bibfnamefont {E.~W.}\ \bibnamefont {Meijer}},\ and\ \bibinfo {author} {\bibfnamefont {R.}~\bibnamefont {Naaman}},\ }\bibfield  {title} {\bibinfo {title} {Control of electrons’ spin eliminates hydrogen peroxide formation during water splitting},\ }\href {https://doi.org/10.1021/jacs.6b12971} {\bibfield  {journal} {\bibinfo  {journal} {Journal of the American Chemical Society}\ }\textbf {\bibinfo {volume} {139}},\ \bibinfo {pages} {2794} (\bibinfo {year} {2017})}\BibitemShut {NoStop}%
\bibitem [{\citenamefont {Liang}\ \emph {et~al.}(2022)\citenamefont {Liang}, \citenamefont {Banjac}, \citenamefont {Martin}, \citenamefont {Zigon}, \citenamefont {Lee}, \citenamefont {Vanthuyne}, \citenamefont {Garcés-Pineda}, \citenamefont {Galán-Mascarós}, \citenamefont {Hu}, \citenamefont {Avarvari},\ and\ \citenamefont {Lingenfelder}}]{Liang2022}%
  \BibitemOpen
  \bibfield  {author} {\bibinfo {author} {\bibfnamefont {Y.}~\bibnamefont {Liang}}, \bibinfo {author} {\bibfnamefont {K.}~\bibnamefont {Banjac}}, \bibinfo {author} {\bibfnamefont {K.}~\bibnamefont {Martin}}, \bibinfo {author} {\bibfnamefont {N.}~\bibnamefont {Zigon}}, \bibinfo {author} {\bibfnamefont {S.}~\bibnamefont {Lee}}, \bibinfo {author} {\bibfnamefont {N.}~\bibnamefont {Vanthuyne}}, \bibinfo {author} {\bibfnamefont {F.~A.}\ \bibnamefont {Garcés-Pineda}}, \bibinfo {author} {\bibfnamefont {J.~R.}\ \bibnamefont {Galán-Mascarós}}, \bibinfo {author} {\bibfnamefont {X.}~\bibnamefont {Hu}}, \bibinfo {author} {\bibfnamefont {N.}~\bibnamefont {Avarvari}},\ and\ \bibinfo {author} {\bibfnamefont {M.}~\bibnamefont {Lingenfelder}},\ }\bibfield  {title} {\bibinfo {title} {Enhancement of electrocatalytic oxygen evolution by chiral molecular functionalization of hybrid 2d electrodes},\ }\bibfield  {journal} {\bibinfo  {journal} {Nature Communications}\ }\textbf {\bibinfo {volume} {13}},\ \href
  {https://doi.org/10.1038/s41467-022-31096-8} {10.1038/s41467-022-31096-8} (\bibinfo {year} {2022})\BibitemShut {NoStop}%
\bibitem [{\citenamefont {Yeganeh}\ \emph {et~al.}(2009)\citenamefont {Yeganeh}, \citenamefont {Ratner}, \citenamefont {Medina},\ and\ \citenamefont {Mujica}}]{yeganeh2009chiral}%
  \BibitemOpen
  \bibfield  {author} {\bibinfo {author} {\bibfnamefont {S.}~\bibnamefont {Yeganeh}}, \bibinfo {author} {\bibfnamefont {M.~A.}\ \bibnamefont {Ratner}}, \bibinfo {author} {\bibfnamefont {E.}~\bibnamefont {Medina}},\ and\ \bibinfo {author} {\bibfnamefont {V.}~\bibnamefont {Mujica}},\ }\bibfield  {title} {\bibinfo {title} {Chiral electron transport: Scattering through helical potentials},\ }\href {https://doi.org/10.1063/1.3167404} {\bibfield  {journal} {\bibinfo  {journal} {The Journal of Chemical Physics}\ }\textbf {\bibinfo {volume} {131}},\ \bibinfo {pages} {014707} (\bibinfo {year} {2009})}\BibitemShut {NoStop}%
\bibitem [{\citenamefont {Gutierrez}\ \emph {et~al.}(2012)\citenamefont {Gutierrez}, \citenamefont {D\'{\i}az}, \citenamefont {Naaman},\ and\ \citenamefont {Cuniberti}}]{gutierrez2012spin}%
  \BibitemOpen
  \bibfield  {author} {\bibinfo {author} {\bibfnamefont {R.}~\bibnamefont {Gutierrez}}, \bibinfo {author} {\bibfnamefont {E.}~\bibnamefont {D\'{\i}az}}, \bibinfo {author} {\bibfnamefont {R.}~\bibnamefont {Naaman}},\ and\ \bibinfo {author} {\bibfnamefont {G.}~\bibnamefont {Cuniberti}},\ }\bibfield  {title} {\bibinfo {title} {Spin-selective transport through helical molecular systems},\ }\href {https://doi.org/10.1103/PhysRevB.85.081404} {\bibfield  {journal} {\bibinfo  {journal} {Phys. Rev. B}\ }\textbf {\bibinfo {volume} {85}},\ \bibinfo {pages} {081404(R)} (\bibinfo {year} {2012})}\BibitemShut {NoStop}%
\bibitem [{\citenamefont {Guo}\ and\ \citenamefont {Sun}(2014)}]{guo2014spin}%
  \BibitemOpen
  \bibfield  {author} {\bibinfo {author} {\bibfnamefont {A.-M.}\ \bibnamefont {Guo}}\ and\ \bibinfo {author} {\bibfnamefont {Q.-F.}\ \bibnamefont {Sun}},\ }\bibfield  {title} {\bibinfo {title} {Spin-dependent electron transport in protein-like single-helical molecules},\ }\href {https://doi.org/10.1073/pnas.1407716111} {\bibfield  {journal} {\bibinfo  {journal} {Proceedings of the National Academy of Sciences}\ }\textbf {\bibinfo {volume} {111}},\ \bibinfo {pages} {11658} (\bibinfo {year} {2014})}\BibitemShut {NoStop}%
\bibitem [{\citenamefont {Varela}\ \emph {et~al.}(2013)\citenamefont {Varela}, \citenamefont {Medina}, \citenamefont {López},\ and\ \citenamefont {Mujica}}]{varela2014inelastic}%
  \BibitemOpen
  \bibfield  {author} {\bibinfo {author} {\bibfnamefont {S.}~\bibnamefont {Varela}}, \bibinfo {author} {\bibfnamefont {E.}~\bibnamefont {Medina}}, \bibinfo {author} {\bibfnamefont {F.}~\bibnamefont {López}},\ and\ \bibinfo {author} {\bibfnamefont {V.}~\bibnamefont {Mujica}},\ }\bibfield  {title} {\bibinfo {title} {Inelastic electron scattering from a helical potential: transverse polarization and the structure factor in the single scattering approximation},\ }\href {https://doi.org/10.1088/0953-8984/26/1/015008} {\bibfield  {journal} {\bibinfo  {journal} {Journal of Physics: Condensed Matter}\ }\textbf {\bibinfo {volume} {26}},\ \bibinfo {pages} {015008} (\bibinfo {year} {2013})}\BibitemShut {NoStop}%
\bibitem [{\citenamefont {Varela}\ \emph {et~al.}(2016)\citenamefont {Varela}, \citenamefont {Mujica},\ and\ \citenamefont {Medina}}]{varela2016effective}%
  \BibitemOpen
  \bibfield  {author} {\bibinfo {author} {\bibfnamefont {S.}~\bibnamefont {Varela}}, \bibinfo {author} {\bibfnamefont {V.}~\bibnamefont {Mujica}},\ and\ \bibinfo {author} {\bibfnamefont {E.}~\bibnamefont {Medina}},\ }\bibfield  {title} {\bibinfo {title} {Effective spin-orbit couplings in an analytical tight-binding model of dna: Spin filtering and chiral spin transport},\ }\href {https://doi.org/10.1103/PhysRevB.93.155436} {\bibfield  {journal} {\bibinfo  {journal} {Phys. Rev. B}\ }\textbf {\bibinfo {volume} {93}},\ \bibinfo {pages} {155436} (\bibinfo {year} {2016})}\BibitemShut {NoStop}%
\bibitem [{\citenamefont {Sala}\ \emph {et~al.}(2026)\citenamefont {Sala}, \citenamefont {Behera}, \citenamefont {Roy~Karmakar}, \citenamefont {Moioli}, \citenamefont {Martinazzo},\ and\ \citenamefont {Cococcioni}}]{sala2026spin}%
  \BibitemOpen
  \bibfield  {author} {\bibinfo {author} {\bibfnamefont {R.}~\bibnamefont {Sala}}, \bibinfo {author} {\bibfnamefont {S.~K.}\ \bibnamefont {Behera}}, \bibinfo {author} {\bibfnamefont {A.}~\bibnamefont {Roy~Karmakar}}, \bibinfo {author} {\bibfnamefont {M.}~\bibnamefont {Moioli}}, \bibinfo {author} {\bibfnamefont {R.}~\bibnamefont {Martinazzo}},\ and\ \bibinfo {author} {\bibfnamefont {M.}~\bibnamefont {Cococcioni}},\ }\bibfield  {title} {\bibinfo {title} {Spin–orbit coupling and beyond in chiral-induced spin selectivity},\ }\href {https://doi.org/10.1039/d5nr04557f} {\bibfield  {journal} {\bibinfo  {journal} {Nanoscale}\ }\textbf {\bibinfo {volume} {18}},\ \bibinfo {pages} {9994} (\bibinfo {year} {2026})}\BibitemShut {NoStop}%
\bibitem [{\citenamefont {Upadhyay}\ and\ \citenamefont {Levy}(2026)}]{upadhyay2026weak}%
  \BibitemOpen
  \bibfield  {author} {\bibinfo {author} {\bibfnamefont {V.}~\bibnamefont {Upadhyay}}\ and\ \bibinfo {author} {\bibfnamefont {A.}~\bibnamefont {Levy}},\ }\bibfield  {title} {\bibinfo {title} {Weak electron–phonon coupling is insufficient to generate significant ciss in two-terminal transport},\ }\href {https://doi.org/10.1063/5.0324706} {\bibfield  {journal} {\bibinfo  {journal} {The Journal of Chemical Physics}\ }\textbf {\bibinfo {volume} {164}},\ \bibinfo {pages} {164303} (\bibinfo {year} {2026})}\BibitemShut {NoStop}%
\bibitem [{\citenamefont {Ghosh}\ \emph {et~al.}(2026)\citenamefont {Ghosh}, \citenamefont {Wittmann}, \citenamefont {Matthes},\ and\ \citenamefont {Bürgler}}]{ghosh2026chirality}%
  \BibitemOpen
  \bibfield  {author} {\bibinfo {author} {\bibfnamefont {S.}~\bibnamefont {Ghosh}}, \bibinfo {author} {\bibfnamefont {A.}~\bibnamefont {Wittmann}}, \bibinfo {author} {\bibfnamefont {F.}~\bibnamefont {Matthes}},\ and\ \bibinfo {author} {\bibfnamefont {D.~E.}\ \bibnamefont {Bürgler}},\ }\href {https://arxiv.org/abs/2606.17865} {\bibinfo {title} {Chirality-induced spin selectivity without intrinsic spin-orbit coupling: Role of current-induced molecular orbital moment}} (\bibinfo {year} {2026}),\ \Eprint {https://arxiv.org/abs/2606.17865} {arXiv:2606.17865 [cond-mat.mes-hall]} \BibitemShut {NoStop}%
\bibitem [{\citenamefont {Adhikari}\ \emph {et~al.}(2023)\citenamefont {Adhikari}, \citenamefont {Liu}, \citenamefont {Wang}, \citenamefont {Hua}, \citenamefont {Liu}, \citenamefont {Lochner}, \citenamefont {Schlottmann}, \citenamefont {Yan}, \citenamefont {Zhao},\ and\ \citenamefont {Xiong}}]{Adhikari2023}%
  \BibitemOpen
  \bibfield  {author} {\bibinfo {author} {\bibfnamefont {Y.}~\bibnamefont {Adhikari}}, \bibinfo {author} {\bibfnamefont {T.}~\bibnamefont {Liu}}, \bibinfo {author} {\bibfnamefont {H.}~\bibnamefont {Wang}}, \bibinfo {author} {\bibfnamefont {Z.}~\bibnamefont {Hua}}, \bibinfo {author} {\bibfnamefont {H.}~\bibnamefont {Liu}}, \bibinfo {author} {\bibfnamefont {E.}~\bibnamefont {Lochner}}, \bibinfo {author} {\bibfnamefont {P.}~\bibnamefont {Schlottmann}}, \bibinfo {author} {\bibfnamefont {B.}~\bibnamefont {Yan}}, \bibinfo {author} {\bibfnamefont {J.}~\bibnamefont {Zhao}},\ and\ \bibinfo {author} {\bibfnamefont {P.}~\bibnamefont {Xiong}},\ }\bibfield  {title} {\bibinfo {title} {Interplay of structural chirality, electron spin and topological orbital in chiral molecular spin valves},\ }\bibfield  {journal} {\bibinfo  {journal} {Nature Communications}\ }\textbf {\bibinfo {volume} {14}},\ \href {https://doi.org/10.1038/s41467-023-40884-9} {10.1038/s41467-023-40884-9} (\bibinfo {year} {2023})\BibitemShut {NoStop}%
\bibitem [{\citenamefont {Liu}\ \emph {et~al.}(2021)\citenamefont {Liu}, \citenamefont {Xiao}, \citenamefont {Koo},\ and\ \citenamefont {Yan}}]{Liu2021}%
  \BibitemOpen
  \bibfield  {author} {\bibinfo {author} {\bibfnamefont {Y.}~\bibnamefont {Liu}}, \bibinfo {author} {\bibfnamefont {J.}~\bibnamefont {Xiao}}, \bibinfo {author} {\bibfnamefont {J.}~\bibnamefont {Koo}},\ and\ \bibinfo {author} {\bibfnamefont {B.}~\bibnamefont {Yan}},\ }\bibfield  {title} {\bibinfo {title} {Chirality-driven topological electronic structure of dna-like materials},\ }\bibfield  {journal} {\bibinfo  {journal} {Nature Materials}\ }\textbf {\bibinfo {volume} {20}},\ \href {https://doi.org/10.1038/s41563-021-00924-5} {10.1038/s41563-021-00924-5} (\bibinfo {year} {2021})\BibitemShut {NoStop}%
\bibitem [{\citenamefont {Gersten}\ \emph {et~al.}(2013)\citenamefont {Gersten}, \citenamefont {Kaasbjerg},\ and\ \citenamefont {Nitzan}}]{Gersten2013}%
  \BibitemOpen
  \bibfield  {author} {\bibinfo {author} {\bibfnamefont {J.}~\bibnamefont {Gersten}}, \bibinfo {author} {\bibfnamefont {K.}~\bibnamefont {Kaasbjerg}},\ and\ \bibinfo {author} {\bibfnamefont {A.}~\bibnamefont {Nitzan}},\ }\bibfield  {title} {\bibinfo {title} {Induced spin filtering in electron transmission through chiral molecular layers adsorbed on metals with strong spin-orbit coupling},\ }\href {https://doi.org/10.1063/1.4820907} {\bibfield  {journal} {\bibinfo  {journal} {The Journal of Chemical Physics}\ }\textbf {\bibinfo {volume} {139}},\ \bibinfo {pages} {114111} (\bibinfo {year} {2013})}\BibitemShut {NoStop}%
\bibitem [{\citenamefont {Go}\ and\ \citenamefont {Lee}(2020)}]{go2020orbital}%
  \BibitemOpen
  \bibfield  {author} {\bibinfo {author} {\bibfnamefont {D.}~\bibnamefont {Go}}\ and\ \bibinfo {author} {\bibfnamefont {H.-W.}\ \bibnamefont {Lee}},\ }\bibfield  {title} {\bibinfo {title} {Orbital torque: Torque generation by orbital current injection},\ }\href {https://doi.org/10.1103/PhysRevResearch.2.013177} {\bibfield  {journal} {\bibinfo  {journal} {Phys. Rev. Res.}\ }\textbf {\bibinfo {volume} {2}},\ \bibinfo {pages} {013177} (\bibinfo {year} {2020})}\BibitemShut {NoStop}%
\bibitem [{\citenamefont {Ding}\ \emph {et~al.}(2020)\citenamefont {Ding}, \citenamefont {Ross}, \citenamefont {Go}, \citenamefont {Baldrati}, \citenamefont {Ren}, \citenamefont {Freimuth}, \citenamefont {Becker}, \citenamefont {Kammerbauer}, \citenamefont {Yang}, \citenamefont {Jakob}, \citenamefont {Mokrousov},\ and\ \citenamefont {Kl{\"a}ui}}]{Ding2020}%
  \BibitemOpen
  \bibfield  {author} {\bibinfo {author} {\bibfnamefont {S.}~\bibnamefont {Ding}}, \bibinfo {author} {\bibfnamefont {A.}~\bibnamefont {Ross}}, \bibinfo {author} {\bibfnamefont {D.}~\bibnamefont {Go}}, \bibinfo {author} {\bibfnamefont {L.}~\bibnamefont {Baldrati}}, \bibinfo {author} {\bibfnamefont {Z.}~\bibnamefont {Ren}}, \bibinfo {author} {\bibfnamefont {F.}~\bibnamefont {Freimuth}}, \bibinfo {author} {\bibfnamefont {S.}~\bibnamefont {Becker}}, \bibinfo {author} {\bibfnamefont {F.}~\bibnamefont {Kammerbauer}}, \bibinfo {author} {\bibfnamefont {J.}~\bibnamefont {Yang}}, \bibinfo {author} {\bibfnamefont {G.}~\bibnamefont {Jakob}}, \bibinfo {author} {\bibfnamefont {Y.}~\bibnamefont {Mokrousov}},\ and\ \bibinfo {author} {\bibfnamefont {M.}~\bibnamefont {Kl{\"a}ui}},\ }\bibfield  {title} {\bibinfo {title} {Harnessing orbital-to-spin conversion of interfacial orbital currents for efficient spin-orbit torques},\ }\href {https://doi.org/10.1103/PhysRevLett.125.177201} {\bibfield  {journal} {\bibinfo  {journal}
  {Phys. Rev. Lett.}\ }\textbf {\bibinfo {volume} {125}},\ \bibinfo {pages} {177201} (\bibinfo {year} {2020})}\BibitemShut {NoStop}%
\bibitem [{\citenamefont {Kim}\ \emph {et~al.}(2023{\natexlab{a}})\citenamefont {Kim}, \citenamefont {Uzuhashi}, \citenamefont {Horio}, \citenamefont {Senoo}, \citenamefont {Go}, \citenamefont {Jo}, \citenamefont {Sumi}, \citenamefont {Wada}, \citenamefont {Matsuda}, \citenamefont {Ohkubo}, \citenamefont {Mitani}, \citenamefont {Lee},\ and\ \citenamefont {Otani}}]{KimJ2023orbital}%
  \BibitemOpen
  \bibfield  {author} {\bibinfo {author} {\bibfnamefont {J.}~\bibnamefont {Kim}}, \bibinfo {author} {\bibfnamefont {J.}~\bibnamefont {Uzuhashi}}, \bibinfo {author} {\bibfnamefont {M.}~\bibnamefont {Horio}}, \bibinfo {author} {\bibfnamefont {T.}~\bibnamefont {Senoo}}, \bibinfo {author} {\bibfnamefont {D.}~\bibnamefont {Go}}, \bibinfo {author} {\bibfnamefont {D.}~\bibnamefont {Jo}}, \bibinfo {author} {\bibfnamefont {T.}~\bibnamefont {Sumi}}, \bibinfo {author} {\bibfnamefont {T.}~\bibnamefont {Wada}}, \bibinfo {author} {\bibfnamefont {I.}~\bibnamefont {Matsuda}}, \bibinfo {author} {\bibfnamefont {T.}~\bibnamefont {Ohkubo}}, \bibinfo {author} {\bibfnamefont {S.}~\bibnamefont {Mitani}}, \bibinfo {author} {\bibfnamefont {H.-W.}\ \bibnamefont {Lee}},\ and\ \bibinfo {author} {\bibfnamefont {Y.}~\bibnamefont {Otani}},\ }\bibfield  {title} {\bibinfo {title} {Oxide layer dependent orbital torque efficiency in ferromagnet/cu/oxide heterostructures},\ }\href {https://doi.org/10.1103/PhysRevMaterials.7.L111401} {\bibfield
  {journal} {\bibinfo  {journal} {Phys. Rev. Mater.}\ }\textbf {\bibinfo {volume} {7}},\ \bibinfo {pages} {L111401} (\bibinfo {year} {2023}{\natexlab{a}})}\BibitemShut {NoStop}%
\bibitem [{\citenamefont {Bernevig}\ \emph {et~al.}(2005)\citenamefont {Bernevig}, \citenamefont {Hughes},\ and\ \citenamefont {Zhang}}]{bernevig2005orbitronics}%
  \BibitemOpen
  \bibfield  {author} {\bibinfo {author} {\bibfnamefont {B.~A.}\ \bibnamefont {Bernevig}}, \bibinfo {author} {\bibfnamefont {T.~L.}\ \bibnamefont {Hughes}},\ and\ \bibinfo {author} {\bibfnamefont {S.-C.}\ \bibnamefont {Zhang}},\ }\bibfield  {title} {\bibinfo {title} {Orbitronics: The intrinsic orbital current in $p$-doped silicon},\ }\href {https://doi.org/10.1103/PhysRevLett.95.066601} {\bibfield  {journal} {\bibinfo  {journal} {Phys. Rev. Lett.}\ }\textbf {\bibinfo {volume} {95}},\ \bibinfo {pages} {066601} (\bibinfo {year} {2005})}\BibitemShut {NoStop}%
\bibitem [{\citenamefont {Go}\ \emph {et~al.}(2018)\citenamefont {Go}, \citenamefont {Jo}, \citenamefont {Kim},\ and\ \citenamefont {Lee}}]{go2018intrinsic}%
  \BibitemOpen
  \bibfield  {author} {\bibinfo {author} {\bibfnamefont {D.}~\bibnamefont {Go}}, \bibinfo {author} {\bibfnamefont {D.}~\bibnamefont {Jo}}, \bibinfo {author} {\bibfnamefont {C.}~\bibnamefont {Kim}},\ and\ \bibinfo {author} {\bibfnamefont {H.-W.}\ \bibnamefont {Lee}},\ }\bibfield  {title} {\bibinfo {title} {Intrinsic spin and orbital hall effects from orbital texture},\ }\href {https://doi.org/10.1103/PhysRevLett.121.086602} {\bibfield  {journal} {\bibinfo  {journal} {Phys. Rev. Lett.}\ }\textbf {\bibinfo {volume} {121}},\ \bibinfo {pages} {086602} (\bibinfo {year} {2018})}\BibitemShut {NoStop}%
\bibitem [{\citenamefont {Jo}\ \emph {et~al.}(2018)\citenamefont {Jo}, \citenamefont {Go},\ and\ \citenamefont {Lee}}]{jo2018gigantic}%
  \BibitemOpen
  \bibfield  {author} {\bibinfo {author} {\bibfnamefont {D.}~\bibnamefont {Jo}}, \bibinfo {author} {\bibfnamefont {D.}~\bibnamefont {Go}},\ and\ \bibinfo {author} {\bibfnamefont {H.-W.}\ \bibnamefont {Lee}},\ }\bibfield  {title} {\bibinfo {title} {Gigantic intrinsic orbital hall effects in weakly spin-orbit coupled metals},\ }\href {https://doi.org/10.1103/PhysRevB.98.214405} {\bibfield  {journal} {\bibinfo  {journal} {Phys. Rev. B}\ }\textbf {\bibinfo {volume} {98}},\ \bibinfo {pages} {214405} (\bibinfo {year} {2018})}\BibitemShut {NoStop}%
\bibitem [{\citenamefont {Canonico}\ \emph {et~al.}(2020)\citenamefont {Canonico}, \citenamefont {Cysne}, \citenamefont {Molina-Sanchez}, \citenamefont {Muniz},\ and\ \citenamefont {Rappoport}}]{canonico2020orbital}%
  \BibitemOpen
  \bibfield  {author} {\bibinfo {author} {\bibfnamefont {L.~M.}\ \bibnamefont {Canonico}}, \bibinfo {author} {\bibfnamefont {T.~P.}\ \bibnamefont {Cysne}}, \bibinfo {author} {\bibfnamefont {A.}~\bibnamefont {Molina-Sanchez}}, \bibinfo {author} {\bibfnamefont {R.~B.}\ \bibnamefont {Muniz}},\ and\ \bibinfo {author} {\bibfnamefont {T.~G.}\ \bibnamefont {Rappoport}},\ }\bibfield  {title} {\bibinfo {title} {Orbital hall insulating phase in transition metal dichalcogenide monolayers},\ }\href {https://doi.org/10.1103/PhysRevB.101.161409} {\bibfield  {journal} {\bibinfo  {journal} {Phys. Rev. B}\ }\textbf {\bibinfo {volume} {101}},\ \bibinfo {pages} {161409(R)} (\bibinfo {year} {2020})}\BibitemShut {NoStop}%
\bibitem [{\citenamefont {Choi}\ \emph {et~al.}(2023)\citenamefont {Choi}, \citenamefont {Jo}, \citenamefont {Ko}, \citenamefont {Go}, \citenamefont {Kim}, \citenamefont {Park}, \citenamefont {Kim}, \citenamefont {Min}, \citenamefont {Choi},\ and\ \citenamefont {Lee}}]{Choi2023}%
  \BibitemOpen
  \bibfield  {author} {\bibinfo {author} {\bibfnamefont {Y.-G.}\ \bibnamefont {Choi}}, \bibinfo {author} {\bibfnamefont {D.}~\bibnamefont {Jo}}, \bibinfo {author} {\bibfnamefont {K.-H.}\ \bibnamefont {Ko}}, \bibinfo {author} {\bibfnamefont {D.}~\bibnamefont {Go}}, \bibinfo {author} {\bibfnamefont {K.-H.}\ \bibnamefont {Kim}}, \bibinfo {author} {\bibfnamefont {H.~G.}\ \bibnamefont {Park}}, \bibinfo {author} {\bibfnamefont {C.}~\bibnamefont {Kim}}, \bibinfo {author} {\bibfnamefont {B.-C.}\ \bibnamefont {Min}}, \bibinfo {author} {\bibfnamefont {G.-M.}\ \bibnamefont {Choi}},\ and\ \bibinfo {author} {\bibfnamefont {H.-W.}\ \bibnamefont {Lee}},\ }\bibfield  {title} {\bibinfo {title} {Observation of the orbital hall effect in a light metal ti},\ }\bibfield  {journal} {\bibinfo  {journal} {Nature}\ }\textbf {\bibinfo {volume} {619}},\ \href {https://doi.org/10.1038/s41586-023-06101-9} {10.1038/s41586-023-06101-9} (\bibinfo {year} {2023})\BibitemShut {NoStop}%
\bibitem [{\citenamefont {Lyalin}\ \emph {et~al.}(2023)\citenamefont {Lyalin}, \citenamefont {Alikhah}, \citenamefont {Berritta}, \citenamefont {Oppeneer},\ and\ \citenamefont {Kawakami}}]{Lyanlin2023}%
  \BibitemOpen
  \bibfield  {author} {\bibinfo {author} {\bibfnamefont {I.}~\bibnamefont {Lyalin}}, \bibinfo {author} {\bibfnamefont {S.}~\bibnamefont {Alikhah}}, \bibinfo {author} {\bibfnamefont {M.}~\bibnamefont {Berritta}}, \bibinfo {author} {\bibfnamefont {P.~M.}\ \bibnamefont {Oppeneer}},\ and\ \bibinfo {author} {\bibfnamefont {R.~K.}\ \bibnamefont {Kawakami}},\ }\bibfield  {title} {\bibinfo {title} {Magneto-optical detection of the orbital hall effect in chromium},\ }\href {https://doi.org/10.1103/PhysRevLett.131.156702} {\bibfield  {journal} {\bibinfo  {journal} {Phys. Rev. Lett.}\ }\textbf {\bibinfo {volume} {131}},\ \bibinfo {pages} {156702} (\bibinfo {year} {2023})}\BibitemShut {NoStop}%
\bibitem [{\citenamefont {Sala}\ \emph {et~al.}(2023)\citenamefont {Sala}, \citenamefont {Wang}, \citenamefont {Legrand},\ and\ \citenamefont {Gambardella}}]{Sala2023}%
  \BibitemOpen
  \bibfield  {author} {\bibinfo {author} {\bibfnamefont {G.}~\bibnamefont {Sala}}, \bibinfo {author} {\bibfnamefont {H.}~\bibnamefont {Wang}}, \bibinfo {author} {\bibfnamefont {W.}~\bibnamefont {Legrand}},\ and\ \bibinfo {author} {\bibfnamefont {P.}~\bibnamefont {Gambardella}},\ }\bibfield  {title} {\bibinfo {title} {Orbital hanle magnetoresistance in a $3d$ transition metal},\ }\href {https://doi.org/10.1103/PhysRevLett.131.156703} {\bibfield  {journal} {\bibinfo  {journal} {Phys. Rev. Lett.}\ }\textbf {\bibinfo {volume} {131}},\ \bibinfo {pages} {156703} (\bibinfo {year} {2023})}\BibitemShut {NoStop}%
\bibitem [{\citenamefont {Kontani}\ \emph {et~al.}(2009)\citenamefont {Kontani}, \citenamefont {Tanaka}, \citenamefont {Hirashima}, \citenamefont {Yamada},\ and\ \citenamefont {Inoue}}]{kontani2009giant}%
  \BibitemOpen
  \bibfield  {author} {\bibinfo {author} {\bibfnamefont {H.}~\bibnamefont {Kontani}}, \bibinfo {author} {\bibfnamefont {T.}~\bibnamefont {Tanaka}}, \bibinfo {author} {\bibfnamefont {D.~S.}\ \bibnamefont {Hirashima}}, \bibinfo {author} {\bibfnamefont {K.}~\bibnamefont {Yamada}},\ and\ \bibinfo {author} {\bibfnamefont {J.}~\bibnamefont {Inoue}},\ }\bibfield  {title} {\bibinfo {title} {Giant orbital hall effect in transition metals: Origin of large spin and anomalous hall effects},\ }\href {https://doi.org/10.1103/PhysRevLett.102.016601} {\bibfield  {journal} {\bibinfo  {journal} {Phys. Rev. Lett.}\ }\textbf {\bibinfo {volume} {102}},\ \bibinfo {pages} {016601} (\bibinfo {year} {2009})}\BibitemShut {NoStop}%
\bibitem [{\citenamefont {Go}\ \emph {et~al.}(2017)\citenamefont {Go}, \citenamefont {Hanke}, \citenamefont {Buhl}, \citenamefont {Freimuth}, \citenamefont {Bihlmayer}, \citenamefont {Lee}, \citenamefont {Mokrousov},\ and\ \citenamefont {Bl\"{u}gel}}]{Go2017}%
  \BibitemOpen
  \bibfield  {author} {\bibinfo {author} {\bibfnamefont {D.}~\bibnamefont {Go}}, \bibinfo {author} {\bibfnamefont {J.-P.}\ \bibnamefont {Hanke}}, \bibinfo {author} {\bibfnamefont {P.~M.}\ \bibnamefont {Buhl}}, \bibinfo {author} {\bibfnamefont {F.}~\bibnamefont {Freimuth}}, \bibinfo {author} {\bibfnamefont {G.}~\bibnamefont {Bihlmayer}}, \bibinfo {author} {\bibfnamefont {H.-W.}\ \bibnamefont {Lee}}, \bibinfo {author} {\bibfnamefont {Y.}~\bibnamefont {Mokrousov}},\ and\ \bibinfo {author} {\bibfnamefont {S.}~\bibnamefont {Bl\"{u}gel}},\ }\bibfield  {title} {\bibinfo {title} {Toward surface orbitronics: giant orbital magnetism from the orbital rashba effect at the surface of sp-metals},\ }\bibfield  {journal} {\bibinfo  {journal} {Scientific Reports}\ }\textbf {\bibinfo {volume} {7}},\ \href {https://doi.org/10.1038/srep46742} {10.1038/srep46742} (\bibinfo {year} {2017})\BibitemShut {NoStop}%
\bibitem [{\citenamefont {Salemi}\ \emph {et~al.}(2019)\citenamefont {Salemi}, \citenamefont {Berritta}, \citenamefont {Nandy},\ and\ \citenamefont {Oppeneer}}]{Salemi2019}%
  \BibitemOpen
  \bibfield  {author} {\bibinfo {author} {\bibfnamefont {L.}~\bibnamefont {Salemi}}, \bibinfo {author} {\bibfnamefont {M.}~\bibnamefont {Berritta}}, \bibinfo {author} {\bibfnamefont {A.~K.}\ \bibnamefont {Nandy}},\ and\ \bibinfo {author} {\bibfnamefont {P.~M.}\ \bibnamefont {Oppeneer}},\ }\bibfield  {title} {\bibinfo {title} {Orbitally dominated rashba-edelstein effect in noncentrosymmetric antiferromagnets},\ }\href {https://doi.org/10.1038/s41467-019-13367-z} {\bibfield  {journal} {\bibinfo  {journal} {Nature}\ }\textbf {\bibinfo {volume} {10}},\ \bibinfo {pages} {5381} (\bibinfo {year} {2019})}\BibitemShut {NoStop}%
\bibitem [{\citenamefont {Johansson}\ \emph {et~al.}(2021)\citenamefont {Johansson}, \citenamefont {G{\"o}bel}, \citenamefont {Henk}, \citenamefont {Bibes},\ and\ \citenamefont {Mertig}}]{Johansson2021}%
  \BibitemOpen
  \bibfield  {author} {\bibinfo {author} {\bibfnamefont {A.}~\bibnamefont {Johansson}}, \bibinfo {author} {\bibfnamefont {B.}~\bibnamefont {G{\"o}bel}}, \bibinfo {author} {\bibfnamefont {J.}~\bibnamefont {Henk}}, \bibinfo {author} {\bibfnamefont {M.}~\bibnamefont {Bibes}},\ and\ \bibinfo {author} {\bibfnamefont {I.}~\bibnamefont {Mertig}},\ }\bibfield  {title} {\bibinfo {title} {Spin and orbital edelstein effects in a two-dimensional electron gas: Theory and application to ${\mathrm{srtio}}_{3}$ interfaces},\ }\href {https://doi.org/10.1103/PhysRevResearch.3.013275} {\bibfield  {journal} {\bibinfo  {journal} {Phys. Rev. Res.}\ }\textbf {\bibinfo {volume} {3}},\ \bibinfo {pages} {013275} (\bibinfo {year} {2021})}\BibitemShut {NoStop}%
\bibitem [{\citenamefont {El~Hamdi}\ \emph {et~al.}(2023)\citenamefont {El~Hamdi}, \citenamefont {Chauleau}, \citenamefont {Boselli}, \citenamefont {Thibault}, \citenamefont {Gorini}, \citenamefont {Smogunov}, \citenamefont {Barreteau}, \citenamefont {Gariglio}, \citenamefont {Triscone},\ and\ \citenamefont {Viret}}]{ElHamdi2023}%
  \BibitemOpen
  \bibfield  {author} {\bibinfo {author} {\bibfnamefont {A.}~\bibnamefont {El~Hamdi}}, \bibinfo {author} {\bibfnamefont {J.-Y.}\ \bibnamefont {Chauleau}}, \bibinfo {author} {\bibfnamefont {M.}~\bibnamefont {Boselli}}, \bibinfo {author} {\bibfnamefont {C.}~\bibnamefont {Thibault}}, \bibinfo {author} {\bibfnamefont {C.}~\bibnamefont {Gorini}}, \bibinfo {author} {\bibfnamefont {A.}~\bibnamefont {Smogunov}}, \bibinfo {author} {\bibfnamefont {C.}~\bibnamefont {Barreteau}}, \bibinfo {author} {\bibfnamefont {S.}~\bibnamefont {Gariglio}}, \bibinfo {author} {\bibfnamefont {J.-M.}\ \bibnamefont {Triscone}},\ and\ \bibinfo {author} {\bibfnamefont {M.}~\bibnamefont {Viret}},\ }\bibfield  {title} {\bibinfo {title} {Observation of the orbital inverse rashba–edelstein effect},\ }\href {https://doi.org/10.1038/s41567-023-02121-4} {\bibfield  {journal} {\bibinfo  {journal} {Nature Physics}\ }\textbf {\bibinfo {volume} {19}},\ \bibinfo {pages} {1855–1860} (\bibinfo {year} {2023})}\BibitemShut {NoStop}%
\bibitem [{\citenamefont {{Levitov}}\ \emph {et~al.}(1985)\citenamefont {{Levitov}}, \citenamefont {{Nazarov}},\ and\ \citenamefont {{Eliashberg}}}]{levitov1985}%
  \BibitemOpen
  \bibfield  {author} {\bibinfo {author} {\bibfnamefont {L.~S.}\ \bibnamefont {{Levitov}}}, \bibinfo {author} {\bibfnamefont {Y.~V.}\ \bibnamefont {{Nazarov}}},\ and\ \bibinfo {author} {\bibfnamefont {G.~M.}\ \bibnamefont {{Eliashberg}}},\ }\bibfield  {title} {\bibinfo {title} {{Magnetoelectric effects in conductors with mirror isomer symmetry}},\ }\href@noop {} {\bibfield  {journal} {\bibinfo  {journal} {Soviet Journal of Experimental and Theoretical Physics}\ }\textbf {\bibinfo {volume} {61}},\ \bibinfo {pages} {133} (\bibinfo {year} {1985})}\BibitemShut {NoStop}%
\bibitem [{\citenamefont {G{\"o}bel}\ \emph {et~al.}(2025{\natexlab{a}})\citenamefont {G{\"o}bel}, \citenamefont {Schimpf},\ and\ \citenamefont {Mertig}}]{Gobel2025helical}%
  \BibitemOpen
  \bibfield  {author} {\bibinfo {author} {\bibfnamefont {B.}~\bibnamefont {G{\"o}bel}}, \bibinfo {author} {\bibfnamefont {L.}~\bibnamefont {Schimpf}},\ and\ \bibinfo {author} {\bibfnamefont {I.}~\bibnamefont {Mertig}},\ }\bibfield  {title} {\bibinfo {title} {Chirality-induced orbital edelstein effect in an analytically solvable model},\ }\href {https://doi.org/10.1103/vpjm-ntbh} {\bibfield  {journal} {\bibinfo  {journal} {Phys. Rev. Res.}\ }\textbf {\bibinfo {volume} {7}},\ \bibinfo {pages} {033180} (\bibinfo {year} {2025}{\natexlab{a}})}\BibitemShut {NoStop}%
\bibitem [{\citenamefont {Johansson}(2024)}]{johansson2024theory}%
  \BibitemOpen
  \bibfield  {author} {\bibinfo {author} {\bibfnamefont {A.}~\bibnamefont {Johansson}},\ }\bibfield  {title} {\bibinfo {title} {Theory of spin and orbital edelstein effects},\ }\href {https://doi.org/10.1088/1361-648X/ad5e2b} {\bibfield  {journal} {\bibinfo  {journal} {Journal of Physics: Condensed Matter}\ }\textbf {\bibinfo {volume} {36}},\ \bibinfo {pages} {423002} (\bibinfo {year} {2024})}\BibitemShut {NoStop}%
\bibitem [{\citenamefont {Yoda}\ \emph {et~al.}(2015)\citenamefont {Yoda}, \citenamefont {Yokoyama},\ and\ \citenamefont {Murakami}}]{Yoda2015}%
  \BibitemOpen
  \bibfield  {author} {\bibinfo {author} {\bibfnamefont {T.}~\bibnamefont {Yoda}}, \bibinfo {author} {\bibfnamefont {T.}~\bibnamefont {Yokoyama}},\ and\ \bibinfo {author} {\bibfnamefont {S.}~\bibnamefont {Murakami}},\ }\bibfield  {title} {\bibinfo {title} {Current-induced orbital and spin magnetizations in crystals with helical structure},\ }\bibfield  {journal} {\bibinfo  {journal} {Scientific Reports}\ }\textbf {\bibinfo {volume} {5}},\ \href {https://doi.org/10.1038/srep12024} {10.1038/srep12024} (\bibinfo {year} {2015})\BibitemShut {NoStop}%
\bibitem [{\citenamefont {{Yoda}}\ \emph {et~al.}(2018)\citenamefont {{Yoda}}, \citenamefont {{Yokoyama}},\ and\ \citenamefont {{Murakami}}}]{Yoda2018}%
  \BibitemOpen
  \bibfield  {author} {\bibinfo {author} {\bibfnamefont {T.}~\bibnamefont {{Yoda}}}, \bibinfo {author} {\bibfnamefont {T.}~\bibnamefont {{Yokoyama}}},\ and\ \bibinfo {author} {\bibfnamefont {S.}~\bibnamefont {{Murakami}}},\ }\bibfield  {title} {\bibinfo {title} {{Orbital Edelstein Effect as a Condensed-Matter Analog of Solenoids}},\ }\href {https://doi.org/10.1021/acs.nanolett.7b04300} {\bibfield  {journal} {\bibinfo  {journal} {Nano Letters}\ }\textbf {\bibinfo {volume} {18}},\ \bibinfo {pages} {916} (\bibinfo {year} {2018})},\ \Eprint {https://arxiv.org/abs/1706.07702} {arXiv:1706.07702 [cond-mat.mes-hall]} \BibitemShut {NoStop}%
\bibitem [{\citenamefont {Kim}\ \emph {et~al.}(2023{\natexlab{b}})\citenamefont {Kim}, \citenamefont {Shin}, \citenamefont {Namgung}, \citenamefont {Park}, \citenamefont {Kim},\ and\ \citenamefont {Kim}}]{KimB2023chiralSe}%
  \BibitemOpen
  \bibfield  {author} {\bibinfo {author} {\bibfnamefont {B.}~\bibnamefont {Kim}}, \bibinfo {author} {\bibfnamefont {D.}~\bibnamefont {Shin}}, \bibinfo {author} {\bibfnamefont {S.}~\bibnamefont {Namgung}}, \bibinfo {author} {\bibfnamefont {N.}~\bibnamefont {Park}}, \bibinfo {author} {\bibfnamefont {K.-W.}\ \bibnamefont {Kim}},\ and\ \bibinfo {author} {\bibfnamefont {J.}~\bibnamefont {Kim}},\ }\bibfield  {title} {\bibinfo {title} {Optoelectronic manifestation of orbital angular momentum driven by chiral hopping in helical se chains},\ }\href {https://doi.org/10.1021/acsnano.3c03893} {\bibfield  {journal} {\bibinfo  {journal} {ACS Nano}\ }\textbf {\bibinfo {volume} {17}},\ \bibinfo {pages} {18873} (\bibinfo {year} {2023}{\natexlab{b}})}\BibitemShut {NoStop}%
\bibitem [{\citenamefont {Furukawa}\ \emph {et~al.}(2017)\citenamefont {Furukawa}, \citenamefont {Shimokawa}, \citenamefont {Kobayashi},\ and\ \citenamefont {Itou}}]{Furukawa2017}%
  \BibitemOpen
  \bibfield  {author} {\bibinfo {author} {\bibfnamefont {T.}~\bibnamefont {Furukawa}}, \bibinfo {author} {\bibfnamefont {Y.}~\bibnamefont {Shimokawa}}, \bibinfo {author} {\bibfnamefont {K.}~\bibnamefont {Kobayashi}},\ and\ \bibinfo {author} {\bibfnamefont {T.}~\bibnamefont {Itou}},\ }\bibfield  {title} {\bibinfo {title} {Observation of current-induced bulk magnetization in elemental tellurium},\ }\bibfield  {journal} {\bibinfo  {journal} {Nature Communications}\ }\textbf {\bibinfo {volume} {8}},\ \href {https://doi.org/10.1038/s41467-017-01093-3} {10.1038/s41467-017-01093-3} (\bibinfo {year} {2017})\BibitemShut {NoStop}%
\bibitem [{\citenamefont {Calavalle}\ \emph {et~al.}(2022)\citenamefont {Calavalle}, \citenamefont {Suárez-Rodríguez}, \citenamefont {Martín-García}, \citenamefont {Johansson}, \citenamefont {Vaz}, \citenamefont {Yang}, \citenamefont {Maznichenko}, \citenamefont {Ostanin}, \citenamefont {Mateo-Alonso}, \citenamefont {Chuvilin}, \citenamefont {Mertig}, \citenamefont {Gobbi}, \citenamefont {Casanova},\ and\ \citenamefont {Hueso}}]{Calavalle2022}%
  \BibitemOpen
  \bibfield  {author} {\bibinfo {author} {\bibfnamefont {F.}~\bibnamefont {Calavalle}}, \bibinfo {author} {\bibfnamefont {M.}~\bibnamefont {Suárez-Rodríguez}}, \bibinfo {author} {\bibfnamefont {B.}~\bibnamefont {Martín-García}}, \bibinfo {author} {\bibfnamefont {A.}~\bibnamefont {Johansson}}, \bibinfo {author} {\bibfnamefont {D.~C.}\ \bibnamefont {Vaz}}, \bibinfo {author} {\bibfnamefont {H.}~\bibnamefont {Yang}}, \bibinfo {author} {\bibfnamefont {I.~V.}\ \bibnamefont {Maznichenko}}, \bibinfo {author} {\bibfnamefont {S.}~\bibnamefont {Ostanin}}, \bibinfo {author} {\bibfnamefont {A.}~\bibnamefont {Mateo-Alonso}}, \bibinfo {author} {\bibfnamefont {A.}~\bibnamefont {Chuvilin}}, \bibinfo {author} {\bibfnamefont {I.}~\bibnamefont {Mertig}}, \bibinfo {author} {\bibfnamefont {M.}~\bibnamefont {Gobbi}}, \bibinfo {author} {\bibfnamefont {F.}~\bibnamefont {Casanova}},\ and\ \bibinfo {author} {\bibfnamefont {L.~E.}\ \bibnamefont {Hueso}},\ }\bibfield  {title} {\bibinfo {title} {Gate-tuneable and chirality-dependent
  charge-to-spin conversion in tellurium nanowires},\ }\href {https://doi.org/10.1038/s41563-022-01211-7} {\bibfield  {journal} {\bibinfo  {journal} {Nature Materials}\ }\textbf {\bibinfo {volume} {21}},\ \bibinfo {pages} {526–532} (\bibinfo {year} {2022})}\BibitemShut {NoStop}%
\bibitem [{\citenamefont {G{\"o}bel}\ \emph {et~al.}(2025{\natexlab{b}})\citenamefont {G{\"o}bel}, \citenamefont {Mertig},\ and\ \citenamefont {Lounis}}]{gobel2025chirality}%
  \BibitemOpen
  \bibfield  {author} {\bibinfo {author} {\bibfnamefont {B.}~\bibnamefont {G{\"o}bel}}, \bibinfo {author} {\bibfnamefont {I.}~\bibnamefont {Mertig}},\ and\ \bibinfo {author} {\bibfnamefont {S.}~\bibnamefont {Lounis}},\ }\bibfield  {title} {\bibinfo {title} {Chirality-induced selectivity of angular momentum by orbital edelstein effect in carbon nanotubes},\ }\href {https://doi.org/https://doi.org/10.1038/s42005-025-02331-7} {\bibfield  {journal} {\bibinfo  {journal} {Communications Physics}\ }\textbf {\bibinfo {volume} {8}},\ \bibinfo {pages} {395} (\bibinfo {year} {2025}{\natexlab{b}})}\BibitemShut {NoStop}%
\bibitem [{\citenamefont {Cordova}\ \emph {et~al.}(2026)\citenamefont {Cordova}, \citenamefont {Berche},\ and\ \citenamefont {Medina}}]{Cordova2026}%
  \BibitemOpen
  \bibfield  {author} {\bibinfo {author} {\bibfnamefont {D.}~\bibnamefont {Cordova}}, \bibinfo {author} {\bibfnamefont {B.}~\bibnamefont {Berche}},\ and\ \bibinfo {author} {\bibfnamefont {E.}~\bibnamefont {Medina}},\ }\bibfield  {title} {\bibinfo {title} {Orbital angular momentum textures and currents in a discrete helix: Equilibrium and linear response},\ }\bibfield  {journal} {\bibinfo  {journal} {The Journal of Chemical Physics}\ }\textbf {\bibinfo {volume} {165}},\ \href {https://doi.org/10.1063/5.0343778} {10.1063/5.0343778} (\bibinfo {year} {2026})\BibitemShut {NoStop}%
\bibitem [{\citenamefont {Chen}\ \emph {et~al.}(2025{\natexlab{a}})\citenamefont {Chen}, \citenamefont {Hod}, \citenamefont {Gersten},\ and\ \citenamefont {Nitzan}}]{Chen2025}%
  \BibitemOpen
  \bibfield  {author} {\bibinfo {author} {\bibfnamefont {Y.}~\bibnamefont {Chen}}, \bibinfo {author} {\bibfnamefont {O.}~\bibnamefont {Hod}}, \bibinfo {author} {\bibfnamefont {J.}~\bibnamefont {Gersten}},\ and\ \bibinfo {author} {\bibfnamefont {A.}~\bibnamefont {Nitzan}},\ }\bibfield  {title} {\bibinfo {title} {Chirality-induced orbital-angular-momentum selectivity in electron transmission and scattering},\ }\href {https://doi.org/10.1021/acs.jctc.5c01410} {\bibfield  {journal} {\bibinfo  {journal} {Journal of Chemical Theory and Computation}\ }\textbf {\bibinfo {volume} {22}},\ \bibinfo {pages} {20–29} (\bibinfo {year} {2025}{\natexlab{a}})}\BibitemShut {NoStop}%
\bibitem [{\citenamefont {Cho}\ \emph {et~al.}(2026)\citenamefont {Cho}, \citenamefont {Lim},\ and\ \citenamefont {Plenio}}]{Cho2026}%
  \BibitemOpen
  \bibfield  {author} {\bibinfo {author} {\bibfnamefont {N.}~\bibnamefont {Cho}}, \bibinfo {author} {\bibfnamefont {J.}~\bibnamefont {Lim}},\ and\ \bibinfo {author} {\bibfnamefont {M.~B.}\ \bibnamefont {Plenio}},\ }\bibfield  {title} {\bibinfo {title} {Chirality-induced orbital selectivity through linear-orbital coupling},\ }\href {https://doi.org/10.1021/acs.jpclett.6c01552} {\bibfield  {journal} {\bibinfo  {journal} {The Journal of Physical Chemistry Letters}\ }\textbf {\bibinfo {volume} {17}},\ \bibinfo {pages} {8535–8540} (\bibinfo {year} {2026})}\BibitemShut {NoStop}%
\bibitem [{\citenamefont {Pezo}\ \emph {et~al.}(2022)\citenamefont {Pezo}, \citenamefont {Garc{\'{\i}}a~Ovalle},\ and\ \citenamefont {Manchon}}]{Pezo2022}%
  \BibitemOpen
  \bibfield  {author} {\bibinfo {author} {\bibfnamefont {A.}~\bibnamefont {Pezo}}, \bibinfo {author} {\bibfnamefont {D.}~\bibnamefont {Garc{\'{\i}}a~Ovalle}},\ and\ \bibinfo {author} {\bibfnamefont {A.}~\bibnamefont {Manchon}},\ }\bibfield  {title} {\bibinfo {title} {Orbital hall effect in crystals: Interatomic versus intra-atomic contributions},\ }\href {https://doi.org/10.1103/PhysRevB.106.104414} {\bibfield  {journal} {\bibinfo  {journal} {Phys. Rev. B}\ }\textbf {\bibinfo {volume} {106}},\ \bibinfo {pages} {104414} (\bibinfo {year} {2022})}\BibitemShut {NoStop}%
\bibitem [{\citenamefont {Pezo}\ \emph {et~al.}(2023)\citenamefont {Pezo}, \citenamefont {Garc{\'{\i}}a~Ovalle},\ and\ \citenamefont {Manchon}}]{Pezo2023}%
  \BibitemOpen
  \bibfield  {author} {\bibinfo {author} {\bibfnamefont {A.}~\bibnamefont {Pezo}}, \bibinfo {author} {\bibfnamefont {D.}~\bibnamefont {Garc{\'{\i}}a~Ovalle}},\ and\ \bibinfo {author} {\bibfnamefont {A.}~\bibnamefont {Manchon}},\ }\bibfield  {title} {\bibinfo {title} {Orbital hall physics in two-dimensional dirac materials},\ }\href {https://doi.org/10.1103/PhysRevB.108.075427} {\bibfield  {journal} {\bibinfo  {journal} {Phys. Rev. B}\ }\textbf {\bibinfo {volume} {108}},\ \bibinfo {pages} {075427} (\bibinfo {year} {2023})}\BibitemShut {NoStop}%
\bibitem [{\citenamefont {Cysne}\ \emph {et~al.}(2022)\citenamefont {Cysne}, \citenamefont {Bhowal}, \citenamefont {Vignale},\ and\ \citenamefont {Rappoport}}]{Cysne2022}%
  \BibitemOpen
  \bibfield  {author} {\bibinfo {author} {\bibfnamefont {T.~P.}\ \bibnamefont {Cysne}}, \bibinfo {author} {\bibfnamefont {S.}~\bibnamefont {Bhowal}}, \bibinfo {author} {\bibfnamefont {G.}~\bibnamefont {Vignale}},\ and\ \bibinfo {author} {\bibfnamefont {T.~G.}\ \bibnamefont {Rappoport}},\ }\bibfield  {title} {\bibinfo {title} {Orbital hall effect in bilayer transition metal dichalcogenides: From the intra-atomic approximation to the bloch states orbital magnetic moment approach},\ }\href {https://doi.org/10.1103/PhysRevB.105.195421} {\bibfield  {journal} {\bibinfo  {journal} {Phys. Rev. B}\ }\textbf {\bibinfo {volume} {105}},\ \bibinfo {pages} {195421} (\bibinfo {year} {2022})}\BibitemShut {NoStop}%
\bibitem [{\citenamefont {Ando}(2000)}]{ando2000spin}%
  \BibitemOpen
  \bibfield  {author} {\bibinfo {author} {\bibfnamefont {T.}~\bibnamefont {Ando}},\ }\bibfield  {title} {\bibinfo {title} {Spin-orbit interaction in carbon nanotubes},\ }\href {https://doi.org/10.1143/JPSJ.69.1757} {\bibfield  {journal} {\bibinfo  {journal} {Journal of the Physical Society of Japan}\ }\textbf {\bibinfo {volume} {69}},\ \bibinfo {pages} {1757} (\bibinfo {year} {2000})}\BibitemShut {NoStop}%
\bibitem [{\citenamefont {Geyer}\ \emph {et~al.}(2019)\citenamefont {Geyer}, \citenamefont {Gutierrez}, \citenamefont {Mujica},\ and\ \citenamefont {Cuniberti}}]{geyer2019chirality}%
  \BibitemOpen
  \bibfield  {author} {\bibinfo {author} {\bibfnamefont {M.}~\bibnamefont {Geyer}}, \bibinfo {author} {\bibfnamefont {R.}~\bibnamefont {Gutierrez}}, \bibinfo {author} {\bibfnamefont {V.}~\bibnamefont {Mujica}},\ and\ \bibinfo {author} {\bibfnamefont {G.}~\bibnamefont {Cuniberti}},\ }\bibfield  {title} {\bibinfo {title} {Chirality-induced spin selectivity in a coarse-grained tight-binding model for helicene},\ }\href {https://doi.org/10.1021/acs.jpcc.9b07764} {\bibfield  {journal} {\bibinfo  {journal} {The Journal of Physical Chemistry C}\ }\textbf {\bibinfo {volume} {123}},\ \bibinfo {pages} {27230} (\bibinfo {year} {2019})}\BibitemShut {NoStop}%
\bibitem [{\citenamefont {Mendieta-Alvarez}\ \emph {et~al.}(2026)\citenamefont {Mendieta-Alvarez}, \citenamefont {Bedoya}, \citenamefont {Medina},\ and\ \citenamefont {Kochan}}]{mendieta2026transport}%
  \BibitemOpen
  \bibfield  {author} {\bibinfo {author} {\bibfnamefont {P.}~\bibnamefont {Mendieta-Alvarez}}, \bibinfo {author} {\bibfnamefont {V.}~\bibnamefont {Bedoya}}, \bibinfo {author} {\bibfnamefont {E.}~\bibnamefont {Medina}},\ and\ \bibinfo {author} {\bibfnamefont {D.}~\bibnamefont {Kochan}},\ }\bibfield  {title} {\bibinfo {title} {Transport hamiltonians for helical spintronics: Derivation from symmetries},\ }\href {https://doi.org/10.1063/5.0333936} {\bibfield  {journal} {\bibinfo  {journal} {The Journal of Chemical Physics}\ }\textbf {\bibinfo {volume} {164}},\ \bibinfo {pages} {164115} (\bibinfo {year} {2026})}\BibitemShut {NoStop}%
\bibitem [{\citenamefont {Monta{\~n}es}\ \emph {et~al.}(2024)\citenamefont {Monta{\~n}es}, \citenamefont {Machado}, \citenamefont {Medina},\ and\ \citenamefont {Bonalde}}]{montanes2024magnetic}%
  \BibitemOpen
  \bibfield  {author} {\bibinfo {author} {\bibfnamefont {B.}~\bibnamefont {Monta{\~n}es}}, \bibinfo {author} {\bibfnamefont {P.}~\bibnamefont {Machado}}, \bibinfo {author} {\bibfnamefont {E.}~\bibnamefont {Medina}},\ and\ \bibinfo {author} {\bibfnamefont {I.}~\bibnamefont {Bonalde}},\ }\bibfield  {title} {\bibinfo {title} {Magnetic instability in the spin susceptibility of chiral carbon-based structures},\ }\href {https://doi.org/10.1103/PhysRevB.110.075101} {\bibfield  {journal} {\bibinfo  {journal} {Phys. Rev. B}\ }\textbf {\bibinfo {volume} {110}},\ \bibinfo {pages} {075101} (\bibinfo {year} {2024})}\BibitemShut {NoStop}%
\bibitem [{\citenamefont {Bedoya}\ \emph {et~al.}(2026)\citenamefont {Bedoya}, \citenamefont {Pastawski}, \citenamefont {Fernández-Alcázar},\ and\ \citenamefont {Medina}}]{pastawski2026spin}%
  \BibitemOpen
  \bibfield  {author} {\bibinfo {author} {\bibfnamefont {V.}~\bibnamefont {Bedoya}}, \bibinfo {author} {\bibfnamefont {H.~M.}\ \bibnamefont {Pastawski}}, \bibinfo {author} {\bibfnamefont {L.~J.}\ \bibnamefont {Fernández-Alcázar}},\ and\ \bibinfo {author} {\bibfnamefont {E.}~\bibnamefont {Medina}},\ }\bibfield  {title} {\bibinfo {title} {Spin–charge transport in chirally induced spin selectivity},\ }\href {https://doi.org/10.1063/5.0312418} {\bibfield  {journal} {\bibinfo  {journal} {The Journal of Chemical Physics}\ }\textbf {\bibinfo {volume} {164}},\ \bibinfo {pages} {044306} (\bibinfo {year} {2026})}\BibitemShut {NoStop}%
\bibitem [{\citenamefont {Kato}\ \emph {et~al.}(2026)\citenamefont {Kato}, \citenamefont {Utsumi}, \citenamefont {Entin-Wohlman},\ and\ \citenamefont {Aharony}}]{kato2026inter}%
  \BibitemOpen
  \bibfield  {author} {\bibinfo {author} {\bibfnamefont {T.}~\bibnamefont {Kato}}, \bibinfo {author} {\bibfnamefont {Y.}~\bibnamefont {Utsumi}}, \bibinfo {author} {\bibfnamefont {O.}~\bibnamefont {Entin-Wohlman}},\ and\ \bibinfo {author} {\bibfnamefont {A.}~\bibnamefont {Aharony}},\ }\bibfield  {title} {\bibinfo {title} {Inter-atomic spin--orbit interaction in ap-orbital helical atomic chain},\ }\href {https://doi.org/https://doi.org/10.1140/epjs/s11734-025-02065-1} {\bibfield  {journal} {\bibinfo  {journal} {The European Physical Journal Special Topics}\ }\textbf {\bibinfo {volume} {235}},\ \bibinfo {pages} {3023} (\bibinfo {year} {2026})}\BibitemShut {NoStop}%
\bibitem [{\citenamefont {Harrison}(1989)}]{harrison1989electronic}%
  \BibitemOpen
  \bibfield  {author} {\bibinfo {author} {\bibfnamefont {W.~A.}\ \bibnamefont {Harrison}},\ }\href@noop {} {\emph {\bibinfo {title} {Electronic structure and the properties of solids: the physics of the chemical bond}}}\ (\bibinfo  {publisher} {Courier Corporation},\ \bibinfo {year} {1989})\BibitemShut {NoStop}%
\bibitem [{\citenamefont {White}\ \emph {et~al.}(1993)\citenamefont {White}, \citenamefont {Robertson},\ and\ \citenamefont {Mintmire}}]{White}%
  \BibitemOpen
  \bibfield  {author} {\bibinfo {author} {\bibfnamefont {C.~T.}\ \bibnamefont {White}}, \bibinfo {author} {\bibfnamefont {D.~H.}\ \bibnamefont {Robertson}},\ and\ \bibinfo {author} {\bibfnamefont {J.~W.}\ \bibnamefont {Mintmire}},\ }\bibfield  {title} {\bibinfo {title} {Helical and rotational symmetries of nanoscale graphitic tubules},\ }\href {https://doi.org/10.1103/PhysRevB.47.5485} {\bibfield  {journal} {\bibinfo  {journal} {Phys. Rev. B}\ }\textbf {\bibinfo {volume} {47}},\ \bibinfo {pages} {5485(R)} (\bibinfo {year} {1993})}\BibitemShut {NoStop}%
\bibitem [{\citenamefont {Barros}\ \emph {et~al.}(2006)\citenamefont {Barros}, \citenamefont {Jorio}, \citenamefont {Samsonidze}, \citenamefont {Capaz}, \citenamefont {{Souza Filho}}, \citenamefont {{Mendes Filho}}, \citenamefont {Dresselhaus},\ and\ \citenamefont {Dresselhaus}}]{BARROS2006261}%
  \BibitemOpen
  \bibfield  {author} {\bibinfo {author} {\bibfnamefont {E.~B.}\ \bibnamefont {Barros}}, \bibinfo {author} {\bibfnamefont {A.}~\bibnamefont {Jorio}}, \bibinfo {author} {\bibfnamefont {G.~G.}\ \bibnamefont {Samsonidze}}, \bibinfo {author} {\bibfnamefont {R.~B.}\ \bibnamefont {Capaz}}, \bibinfo {author} {\bibfnamefont {A.~G.}\ \bibnamefont {{Souza Filho}}}, \bibinfo {author} {\bibfnamefont {J.}~\bibnamefont {{Mendes Filho}}}, \bibinfo {author} {\bibfnamefont {G.}~\bibnamefont {Dresselhaus}},\ and\ \bibinfo {author} {\bibfnamefont {M.~S.}\ \bibnamefont {Dresselhaus}},\ }\bibfield  {title} {\bibinfo {title} {Review on the symmetry-related properties of carbon nanotubes},\ }\href {https://doi.org/https://doi.org/10.1016/j.physrep.2006.05.007} {\bibfield  {journal} {\bibinfo  {journal} {Physics Reports}\ }\textbf {\bibinfo {volume} {431}},\ \bibinfo {pages} {261} (\bibinfo {year} {2006})}\BibitemShut {NoStop}%
\bibitem [{\citenamefont {Damnjanovi{\ifmmode \acute{c}\else \'{c}\fi{}}}\ \emph {et~al.}(2007)\citenamefont {Damnjanovi{\ifmmode \acute{c}\else \'{c}\fi{}}}, \citenamefont {Nikoli{\ifmmode \acute{c}\else \'{c}\fi{}}},\ and\ \citenamefont {Milo{\ifmmode \check{s}\else \v{s}\fi{}}evi{\ifmmode \acute{c}\else \'{c}\fi{}}}}]{Damnjanovi}%
  \BibitemOpen
  \bibfield  {author} {\bibinfo {author} {\bibfnamefont {M.}~\bibnamefont {Damnjanovi{\ifmmode \acute{c}\else \'{c}\fi{}}}}, \bibinfo {author} {\bibfnamefont {B.}~\bibnamefont {Nikoli{\ifmmode \acute{c}\else \'{c}\fi{}}}},\ and\ \bibinfo {author} {\bibfnamefont {I.}~\bibnamefont {Milo{\ifmmode \check{s}\else \v{s}\fi{}}evi{\ifmmode \acute{c}\else \'{c}\fi{}}}},\ }\bibfield  {title} {\bibinfo {title} {Symmetry of nanotubes rolled up from arbitrary two-dimensional lattices along an arbitrary chiral vector},\ }\href {https://doi.org/10.1103/PhysRevB.75.033403} {\bibfield  {journal} {\bibinfo  {journal} {Phys. Rev. B}\ }\textbf {\bibinfo {volume} {75}},\ \bibinfo {pages} {033403} (\bibinfo {year} {2007})}\BibitemShut {NoStop}%
\bibitem [{\citenamefont {Cysne}\ \emph {et~al.}(2021)\citenamefont {Cysne}, \citenamefont {Guimar{\~a}es}, \citenamefont {Canonico}, \citenamefont {Rappoport},\ and\ \citenamefont {Muniz}}]{cysne2021orbital}%
  \BibitemOpen
  \bibfield  {author} {\bibinfo {author} {\bibfnamefont {T.~P.}\ \bibnamefont {Cysne}}, \bibinfo {author} {\bibfnamefont {F.~S.~M.}\ \bibnamefont {Guimar{\~a}es}}, \bibinfo {author} {\bibfnamefont {L.~M.}\ \bibnamefont {Canonico}}, \bibinfo {author} {\bibfnamefont {T.~G.}\ \bibnamefont {Rappoport}},\ and\ \bibinfo {author} {\bibfnamefont {R.~B.}\ \bibnamefont {Muniz}},\ }\bibfield  {title} {\bibinfo {title} {Orbital magnetoelectric effect in zigzag nanoribbons of $p$-band systems},\ }\href {https://doi.org/10.1103/PhysRevB.104.165403} {\bibfield  {journal} {\bibinfo  {journal} {Phys. Rev. B}\ }\textbf {\bibinfo {volume} {104}},\ \bibinfo {pages} {165403} (\bibinfo {year} {2021})}\BibitemShut {NoStop}%
\bibitem [{\citenamefont {Go}\ \emph {et~al.}(2020)\citenamefont {Go}, \citenamefont {Freimuth}, \citenamefont {Hanke}, \citenamefont {Xue}, \citenamefont {Gomonay}, \citenamefont {Lee}, \citenamefont {Bl{\"u}gel}, \citenamefont {Haney}, \citenamefont {Lee},\ and\ \citenamefont {Mokrousov}}]{go2020theory}%
  \BibitemOpen
  \bibfield  {author} {\bibinfo {author} {\bibfnamefont {D.}~\bibnamefont {Go}}, \bibinfo {author} {\bibfnamefont {F.}~\bibnamefont {Freimuth}}, \bibinfo {author} {\bibfnamefont {J.-P.}\ \bibnamefont {Hanke}}, \bibinfo {author} {\bibfnamefont {F.}~\bibnamefont {Xue}}, \bibinfo {author} {\bibfnamefont {O.}~\bibnamefont {Gomonay}}, \bibinfo {author} {\bibfnamefont {K.-J.}\ \bibnamefont {Lee}}, \bibinfo {author} {\bibfnamefont {S.}~\bibnamefont {Bl{\"u}gel}}, \bibinfo {author} {\bibfnamefont {P.~M.}\ \bibnamefont {Haney}}, \bibinfo {author} {\bibfnamefont {H.-W.}\ \bibnamefont {Lee}},\ and\ \bibinfo {author} {\bibfnamefont {Y.}~\bibnamefont {Mokrousov}},\ }\bibfield  {title} {\bibinfo {title} {Theory of current-induced angular momentum transfer dynamics in spin-orbit coupled systems},\ }\href {https://doi.org/10.1103/PhysRevResearch.2.033401} {\bibfield  {journal} {\bibinfo  {journal} {Phys. Rev. Res.}\ }\textbf {\bibinfo {volume} {2}},\ \bibinfo {pages} {033401} (\bibinfo {year} {2020})}\BibitemShut {NoStop}%
\bibitem [{\citenamefont {Cysne}\ \emph {et~al.}(2025)\citenamefont {Cysne}, \citenamefont {Canonico}, \citenamefont {Costa}, \citenamefont {Muniz},\ and\ \citenamefont {Rappoport}}]{cysne2025orbitronics}%
  \BibitemOpen
  \bibfield  {author} {\bibinfo {author} {\bibfnamefont {T.~P.}\ \bibnamefont {Cysne}}, \bibinfo {author} {\bibfnamefont {L.~M.}\ \bibnamefont {Canonico}}, \bibinfo {author} {\bibfnamefont {M.}~\bibnamefont {Costa}}, \bibinfo {author} {\bibfnamefont {R.}~\bibnamefont {Muniz}},\ and\ \bibinfo {author} {\bibfnamefont {T.~G.}\ \bibnamefont {Rappoport}},\ }\bibfield  {title} {\bibinfo {title} {Orbitronics in two-dimensional materials},\ }\href {https://doi.org/https://doi.org/10.1038/s44306-025-00103-1} {\bibfield  {journal} {\bibinfo  {journal} {npj Spintronics}\ }\textbf {\bibinfo {volume} {3}},\ \bibinfo {pages} {39} (\bibinfo {year} {2025})}\BibitemShut {NoStop}%
\bibitem [{\citenamefont {Kittel}\ \emph {et~al.}(1976)\citenamefont {Kittel}, \citenamefont {McEuen},\ and\ \citenamefont {McEuen}}]{kittel1976introduction}%
  \BibitemOpen
  \bibfield  {author} {\bibinfo {author} {\bibfnamefont {C.}~\bibnamefont {Kittel}}, \bibinfo {author} {\bibfnamefont {P.}~\bibnamefont {McEuen}},\ and\ \bibinfo {author} {\bibfnamefont {P.}~\bibnamefont {McEuen}},\ }\href@noop {} {\emph {\bibinfo {title} {Introduction to solid state physics}}},\ Vol.~\bibinfo {volume} {8}\ (\bibinfo  {publisher} {wiley New York},\ \bibinfo {year} {1976})\BibitemShut {NoStop}%
\bibitem [{\citenamefont {Grosso}\ and\ \citenamefont {Parravicini}(2013)}]{grosso2013solid}%
  \BibitemOpen
  \bibfield  {author} {\bibinfo {author} {\bibfnamefont {G.}~\bibnamefont {Grosso}}\ and\ \bibinfo {author} {\bibfnamefont {G.~P.}\ \bibnamefont {Parravicini}},\ }\href@noop {} {\emph {\bibinfo {title} {Solid state physics}}}\ (\bibinfo  {publisher} {Academic press},\ \bibinfo {year} {2013})\BibitemShut {NoStop}%
\bibitem [{\citenamefont {Ashcroft}(1976)}]{ashcroft1976solid}%
  \BibitemOpen
  \bibfield  {author} {\bibinfo {author} {\bibfnamefont {N.}~\bibnamefont {Ashcroft}},\ }\bibfield  {title} {\bibinfo {title} {Solid state physics},\ }\href@noop {} {\bibfield  {journal} {\bibinfo  {journal} {Thomson Learning}\ }\textbf {\bibinfo {volume} {39}} (\bibinfo {year} {1976})}\BibitemShut {NoStop}%
\bibitem [{\citenamefont {Sinova}\ \emph {et~al.}(2015)\citenamefont {Sinova}, \citenamefont {Valenzuela}, \citenamefont {Wunderlich}, \citenamefont {Back},\ and\ \citenamefont {Jungwirth}}]{sinova2015spin}%
  \BibitemOpen
  \bibfield  {author} {\bibinfo {author} {\bibfnamefont {J.}~\bibnamefont {Sinova}}, \bibinfo {author} {\bibfnamefont {S.~O.}\ \bibnamefont {Valenzuela}}, \bibinfo {author} {\bibfnamefont {J.}~\bibnamefont {Wunderlich}}, \bibinfo {author} {\bibfnamefont {C.~H.}\ \bibnamefont {Back}},\ and\ \bibinfo {author} {\bibfnamefont {T.}~\bibnamefont {Jungwirth}},\ }\bibfield  {title} {\bibinfo {title} {Spin hall effects},\ }\href {https://doi.org/10.1103/RevModPhys.87.1213} {\bibfield  {journal} {\bibinfo  {journal} {Rev. Mod. Phys.}\ }\textbf {\bibinfo {volume} {87}},\ \bibinfo {pages} {1213} (\bibinfo {year} {2015})}\BibitemShut {NoStop}%
\bibitem [{\citenamefont {Farzaneh}\ and\ \citenamefont {Rakheja}(2020)}]{farzaneh2020intrinsic}%
  \BibitemOpen
  \bibfield  {author} {\bibinfo {author} {\bibfnamefont {S.~M.}\ \bibnamefont {Farzaneh}}\ and\ \bibinfo {author} {\bibfnamefont {S.}~\bibnamefont {Rakheja}},\ }\bibfield  {title} {\bibinfo {title} {Intrinsic spin hall effect in topological insulators: A first-principles study},\ }\href {https://doi.org/10.1103/PhysRevMaterials.4.114202} {\bibfield  {journal} {\bibinfo  {journal} {Phys. Rev. Mater.}\ }\textbf {\bibinfo {volume} {4}},\ \bibinfo {pages} {114202} (\bibinfo {year} {2020})}\BibitemShut {NoStop}%
\bibitem [{\citenamefont {Chen}\ \emph {et~al.}(2025{\natexlab{b}})\citenamefont {Chen}, \citenamefont {Zeng},\ and\ \citenamefont {Zhu}}]{chen2025helicity}%
  \BibitemOpen
  \bibfield  {author} {\bibinfo {author} {\bibfnamefont {W.}~\bibnamefont {Chen}}, \bibinfo {author} {\bibfnamefont {L.}~\bibnamefont {Zeng}},\ and\ \bibinfo {author} {\bibfnamefont {W.}~\bibnamefont {Zhu}},\ }\bibfield  {title} {\bibinfo {title} {Helicity-controlled spin hall angle in 2d altermagnets with rashba spin-orbit coupling},\ }\href {https://doi.org/10.1088/0256-307X/42/1/017201} {\bibfield  {journal} {\bibinfo  {journal} {Chinese Physics Letters}\ }\textbf {\bibinfo {volume} {42}},\ \bibinfo {pages} {017201} (\bibinfo {year} {2025}{\natexlab{b}})}\BibitemShut {NoStop}%
\bibitem [{\citenamefont {da~Silva}\ \emph {et~al.}(2022)\citenamefont {da~Silva}, \citenamefont {Santana}, \citenamefont {Ramos},\ and\ \citenamefont {Barbosa}}]{da2022spin}%
  \BibitemOpen
  \bibfield  {author} {\bibinfo {author} {\bibfnamefont {J.~M.}\ \bibnamefont {da~Silva}}, \bibinfo {author} {\bibfnamefont {F.~A.~F.}\ \bibnamefont {Santana}}, \bibinfo {author} {\bibfnamefont {J.~G. G.~S.}\ \bibnamefont {Ramos}},\ and\ \bibinfo {author} {\bibfnamefont {A.~L.~R.}\ \bibnamefont {Barbosa}},\ }\bibfield  {title} {\bibinfo {title} {Spin hall angle in single-layer graphene},\ }\href {https://doi.org/10.1063/5.0107212} {\bibfield  {journal} {\bibinfo  {journal} {Journal of Applied Physics}\ }\textbf {\bibinfo {volume} {132}},\ \bibinfo {pages} {183901} (\bibinfo {year} {2022})}\BibitemShut {NoStop}%
\bibitem [{\citenamefont {Wang}\ \emph {et~al.}(2014)\citenamefont {Wang}, \citenamefont {Deorani}, \citenamefont {Qiu}, \citenamefont {Kwon},\ and\ \citenamefont {Yang}}]{wang2014determination}%
  \BibitemOpen
  \bibfield  {author} {\bibinfo {author} {\bibfnamefont {Y.}~\bibnamefont {Wang}}, \bibinfo {author} {\bibfnamefont {P.}~\bibnamefont {Deorani}}, \bibinfo {author} {\bibfnamefont {X.}~\bibnamefont {Qiu}}, \bibinfo {author} {\bibfnamefont {J.~H.}\ \bibnamefont {Kwon}},\ and\ \bibinfo {author} {\bibfnamefont {H.}~\bibnamefont {Yang}},\ }\bibfield  {title} {\bibinfo {title} {Determination of intrinsic spin hall angle in pt},\ }\href {https://doi.org/10.1063/1.4898593} {\bibfield  {journal} {\bibinfo  {journal} {Applied Physics Letters}\ }\textbf {\bibinfo {volume} {105}},\ \bibinfo {pages} {152412} (\bibinfo {year} {2014})}\BibitemShut {NoStop}%
\bibitem [{\citenamefont {Mosendz}\ \emph {et~al.}(2010)\citenamefont {Mosendz}, \citenamefont {Pearson}, \citenamefont {Fradin}, \citenamefont {Bauer}, \citenamefont {Bader},\ and\ \citenamefont {Hoffmann}}]{mosendz2010quantifying}%
  \BibitemOpen
  \bibfield  {author} {\bibinfo {author} {\bibfnamefont {O.}~\bibnamefont {Mosendz}}, \bibinfo {author} {\bibfnamefont {J.~E.}\ \bibnamefont {Pearson}}, \bibinfo {author} {\bibfnamefont {F.~Y.}\ \bibnamefont {Fradin}}, \bibinfo {author} {\bibfnamefont {G.~E.~W.}\ \bibnamefont {Bauer}}, \bibinfo {author} {\bibfnamefont {S.~D.}\ \bibnamefont {Bader}},\ and\ \bibinfo {author} {\bibfnamefont {A.}~\bibnamefont {Hoffmann}},\ }\bibfield  {title} {\bibinfo {title} {Quantifying spin hall angles from spin pumping: Experiments and theory},\ }\href {https://doi.org/10.1103/PhysRevLett.104.046601} {\bibfield  {journal} {\bibinfo  {journal} {Phys. Rev. Lett.}\ }\textbf {\bibinfo {volume} {104}},\ \bibinfo {pages} {046601} (\bibinfo {year} {2010})}\BibitemShut {NoStop}%
\bibitem [{\citenamefont {Dickerson}\ \emph {et~al.}(1982)\citenamefont {Dickerson}, \citenamefont {Drew}, \citenamefont {Conner}, \citenamefont {Wing}, \citenamefont {Fratini},\ and\ \citenamefont {Kopka}}]{DickersonR1982}%
  \BibitemOpen
  \bibfield  {author} {\bibinfo {author} {\bibfnamefont {R.~E.}\ \bibnamefont {Dickerson}}, \bibinfo {author} {\bibfnamefont {H.~R.}\ \bibnamefont {Drew}}, \bibinfo {author} {\bibfnamefont {B.~N.}\ \bibnamefont {Conner}}, \bibinfo {author} {\bibfnamefont {R.~M.}\ \bibnamefont {Wing}}, \bibinfo {author} {\bibfnamefont {A.~V.}\ \bibnamefont {Fratini}},\ and\ \bibinfo {author} {\bibfnamefont {M.~L.}\ \bibnamefont {Kopka}},\ }\bibfield  {title} {\bibinfo {title} {The anatomy of a-, b-, and z-dna},\ }\href {https://doi.org/10.1126/science.7071593} {\bibfield  {journal} {\bibinfo  {journal} {Science}\ }\textbf {\bibinfo {volume} {216}},\ \bibinfo {pages} {475} (\bibinfo {year} {1982})},\ \Eprint {https://arxiv.org/abs/https://www.science.org/doi/pdf/10.1126/science.7071593} {https://www.science.org/doi/pdf/10.1126/science.7071593} \BibitemShut {NoStop}%
\bibitem [{\citenamefont {Mandelkern}\ \emph {et~al.}(1981)\citenamefont {Mandelkern}, \citenamefont {Elias}, \citenamefont {Eden},\ and\ \citenamefont {Crothers}}]{MANDELKERN1981153}%
  \BibitemOpen
  \bibfield  {author} {\bibinfo {author} {\bibfnamefont {M.}~\bibnamefont {Mandelkern}}, \bibinfo {author} {\bibfnamefont {J.~G.}\ \bibnamefont {Elias}}, \bibinfo {author} {\bibfnamefont {D.}~\bibnamefont {Eden}},\ and\ \bibinfo {author} {\bibfnamefont {D.~M.}\ \bibnamefont {Crothers}},\ }\bibfield  {title} {\bibinfo {title} {The dimensions of dna in solution},\ }\href {https://doi.org/https://doi.org/10.1016/0022-2836(81)90099-1} {\bibfield  {journal} {\bibinfo  {journal} {Journal of Molecular Biology}\ }\textbf {\bibinfo {volume} {152}},\ \bibinfo {pages} {153} (\bibinfo {year} {1981})}\BibitemShut {NoStop}%
\end{thebibliography}%

\end{document}